\documentclass[journal]{IEEEtran}
\onecolumn
\usepackage{amsmath}        %math
\usepackage{empheq}
\usepackage{mathtools}      %work with package amsmath
\usepackage{amssymb}        %mathsymbols, say arrows, relations symbols
\usepackage{mathrsfs}       %for \mathcal, \mathscr
\usepackage{stmaryrd}       %symbols, say \boxempty
\usepackage{bm}             %bold symbols in math mode
\usepackage{amsfonts}       %blackboard bold letters, fraktur letters
\usepackage{physics}		%\ket, \bra, \ketbra, \derivative
\usepackage{cite}           %\cite
\usepackage{url}            %\url

\usepackage{enumitem}       %enumerate environment,
\usepackage{amsthm}         %theorem environments
\usepackage{nicematrix}     %for block matrix
\usepackage{geometry}
\usepackage{spalign}
\usepackage{booktabs}   %for \toprule \midrule \bottomrule
\usepackage{subcaption}
\usepackage{threeparttable}
\usepackage{multirow}
\usepackage{hyperref}
\usepackage[nameinlink,capitalise,noabbrev]{cleveref}
\crefname{equation}{Eq.}{Eqs.}
\crefname{conjecture}{Conjecture}{Conjectures}
\let\autoref\cref

\theoremstyle{plain}
\newtheorem{theorem}{Theorem}[section]
\newtheorem{lemma}{Lemma}[section]%[theorem]
\newtheorem{corollary}{Corollary}[section]%[theorem]
\newtheorem{conjecture}{Conjecture}[section]

\theoremstyle{definition}

\newcommand\setnd[1]{\qty{#1}}
\newcommand\floor[1]{\left\lfloor {#1} \right\rfloor}
\newcommand\ceil[1]{\left\lceil {#1} \right\rceil}
\newcommand\card[1]{\left|{#1}\right|}

\newcommand\CC{\mathbb{C}}
\newcommand\RR{\mathbb{R}}

\newcommand{\F}{\mathbb{F}}
\newcommand{\EE}{\mathcal{E}}
\DeclareMathOperator{\ord}{\mathrm{ord}}
\DeclareMathOperator{\AME}{\mathrm{AME}}
\newcommand{\defeq}{\coloneq}

\DeclareMathOperator{\wt}{\mathrm{wt}}

\title{Bounds on Approximate $k$-Uniform States}
\author{Yu Ning, Fei Shi, Xiande Zhang, and San Ling
\thanks{Yu Ning is with the School of Physical and Mathematical Sciences, 
Nanyang Technological University, 21 Nanyang Link, Singapore 637371, Singapore 
(email: yu.ning@ntu.edu.sg).}

\thanks{Fei Shi is with the Institute of Quantum Computing and Software, School 
of Computer Science and Engineering, Sun Yat-sen University, Guangzhou
	510006, China (e-mail: shif26@mail.sysu.edu.cn).}
\thanks{Xiande Zhang is with the School of Mathematical Sciences,
	University of Science and Technology of China, Hefei 230026, Anhui, China,
	and also with Hefei National Laboratory, University of Science and
	Technology of China, Hefei 230088, China
	(e-mail: drzhangx@ustc.edu.cn)}%
	
\thanks{San Ling is with the School of Physical and Mathematical Sciences, 
Nanyang Technological University, 21 Nanyang Link, Singapore 637371, Singapore 
(email: lingsan@ntu.edu.sg). He is also with
	VinUniversity, Vinhomes Ocean Park, Gia Lam, Hanoi 100000, Vietnam (email: 
	ling.s@vinuni.edu.vn).}
}

\begin{document}
\maketitle

\begin{abstract}
A $k$-uniform state is a pure state whose $k$-party reduced density matrices are
all equal to the maximally mixed state. $k$-uniform states are important objects
in quantum information theory and have been thoroughly studied in the
literature. However, $k$-uniform states may neither exist for certain
parameters,  nor be exactly realized in physical experiments even when they
exist. These limitations motivated a relaxation of $k$-uniform states, namely
approximate $k$-uniform states, whose $k$-party reduced density matrices are all
sufficiently close to the maximally mixed state. Yet, approximate $k$-uniform
states may still not exist for certain parameters, even if they satisfy a
relaxed condition. In this paper, we show the non-existence of approximate
$k$-uniform states, by generalizing the shadow bound for $k$-uniform states to
approximate $k$-uniform states. As a byproduct, we also establish the shadow
bound for $k$-uniform states in ququart systems, thereby settling a conjecture
posed by Shi et al. [IEEE Trans. Inf. Theory, 71 (2025), 413--425].
\end{abstract}

\section{Introduction}
\label{sec:introduction}
A pure state in $(\CC^q)^{\otimes n}$ is \emph{$k$-uniform} if all of its
$k$-party reduced density matrices are maximally mixed \cite{Scott2004}. As a
class of multipartite highly entangled states, $k$-uniform states are important
objects in quantum information theory and underlie a variety of quantum
information tasks including quantum secret sharing \cite{Helwig2012}, and
quantum information masking \cite{Shi2021}. Moreover, a $k$-uniform state in
$(\CC^q)^{\otimes n}$ is equivalent to an $((n,1,k+1))_q$ quantum
error-correcting code \cite{Scott2004}.

As $k$-uniform states are automatically $(k-1)$-uniform, a fundamental question
is to determine, the largest $k$ such that there exists a $k$-uniform state in
$(\CC^q)^{\otimes n}$ for given $n,q$, denoted as $k(n,q)$. As it is in general
very difficult to determine the exact value of $k(n,q)$, researchers turn to
study bounds on $k(n,q)$. The lower bounds of $k(n,q)$ can be provided through
constructions of $k$-uniform states in $(\CC^q)^{\otimes n}$. There have been
several systematic approaches to the construction of $k$-uniform states in the
literature through classical error-correcting codes
\cite{Calderbank1998,Feng2017}, combinatorial designs
\cite{Goyeneche2014,Goyeneche2015} and graphs states
\cite{LC12,LC15,GraphStates}. For concrete records of constructions of
$k$-uniform states for small $n,q$, we refer to the online database maintained
by Grassl \cite{Grassl:codetables}. In the regime that $q$ is fixed and $n$
tends to infinity, we consider $\lambda_q \coloneq \limsup_{n \to
\infty}\frac{k(n,q)}{n}$. A Gilbert-Varshamov (GV) type bound for symplectic
self-dual codes in $\F_q^{2n}$ was established in \cite{GV02}, which shows that
$\lambda_q \ge H_q^{-1}(\frac{1}{2})$ where $H_q(\cdot)$ is the $q$-ary entropy
function and $q$ is a prime power. By constructions of graph states from random
graphs, it was shown in \cite{LC12} that $\lambda_2 \ge 0.189$, which is the
best known asymptotic lower bound of $\lambda_2$ to our knowledge. In
\cite{Feng2017}, by random symmetric matrices, it was shown that $\lambda_q \ge
\lambda$, where $q=p^a$ is a prime power and $\lambda$ satisfies the equation
$H_2(\lambda) = (1-2\lambda)a\log_2 p$. This non-constructive bound improves the
above GV type bound in \cite{GV02}. Through algebraic geometry codes, a
(polynomial time) constructive but weaker bound was also given in \cite{Feng2017}, stating
that $\lambda_p \ge \frac{1}{2t}\qty(\frac{1}{2}-\frac{1}{p^t-1})$, where $p$ is
a prime and $t$ is any positive integer. 
%But this constructive bound is weaker
%than the non-constructive bounds above.

In this paper, we will be more concerned with upper bounds of $k(n,q)$. The most
fundamental upper bound of $k(n,q)$ can be derived by Schmidt decomposition or
the quantum Singleton bound \cite{Grassl2022}, stating that $k(n,q) \le
\floor{n/2}$, for all $q,n \ge 2$. In particular, $\floor{n/2}$-uniform states
in $(\CC^q)^{\otimes n}$ are also known as \emph{absolutely maximally entangled
(AME)} states, denoted as $\AME(n,q)$. For $q=2$, it is known that $\AME(n,2)$
exists if and only if $n = 2,3,5,6$ \cite{Huber2017AME}. For $q=3$, the
existence of $\AME(n,3)$ remains open only for $n = 11,15$, while for general $q
\ge 4$, the existence of $\AME(n,q)$ is largely open \cite{Huber:AMEtable}.
Scott \cite{Scott2004} further proved that $k(n,q) \le \floor{n/2}-1$ if $n
\gtrapprox 2q^2$.\footnote{We write $f \gtrapprox g$, if $f \ge g + o(g)$.}
Recently, Scott's bound is generalized \cite{Zeng2026ScottType} as $k(n,q) \le
\floor{n/2}-1-l$ for $n \gtrapprox 2(l+1)q^2$ and $l \ge 0$, where the original bound
of Scott is recovered when $l = 0$. For $q=2,3$, the shadow bounds
\cite{Rains1998Shadow,Shi2025} provided with stronger upper bounds on $k(n,q)$
than the generalized Scott's bound, which state that $\lambda_2 \le \frac{1}{3}$
and $\lambda_3 \le \frac{3}{7}$. For the case $q = 4$, it is further conjectured
\cite[Conjecture 9]{Shi2025} that $\lambda_4 \le \frac{8}{17}$, which is stronger
than the generalized Scott's bound.

Although $k$-uniform states have been extensively studied in the literature,
their exact realization is impossible in physical experiments due to inevitable
imperfections of quantum systems in the real world. Moreover, $k$-uniform states
are known not to exist for certain parameters, as suggested by upper bounds on
$k(n,q)$ above.
Motivated by
these limitations, Guo et, al. \cite{guo2025approximate} introduced the notion
of approximate $k$-uniform states, as a relaxation of the more rigid notion of
(exact) $k$-uniform states. For the notion of approximate $k$-uniformity, we only
require the $k$-party reduced density matrices to be sufficiently close to the
maximally mixed state, instead of exact equality. More precisely, a pure state
in $(\CC^q)^{\otimes n}$ is \emph{$\epsilon$-approximate $k$-uniform}, if all of
its $k$-party reduced density matrices are at distance (relative to the
Hilbert-Schmidt norm) at most $\epsilon$ from the maximally mixed state
\cite{guo2025approximate}. Several basic properties of approximate $k$-uniform
states were also developed in \cite{guo2025approximate}. For example, it was
shown that approximate $k$-uniform states are locally indistinguishable from
their exact counterparts without a sufficiently large number of measurements,
showing that approximate $k$-uniform states can be a good replacement for their
exact counterparts in a realastic sense.

Unfortunately, even the relaxed notion of approximate $k$-uniformity cannot
always be fullfilled theoretically. The first result toward this direction is
also derived by Guo et, al. \cite{guo2025approximate}, where the authors
extended the shadow inequality for AME states to approximate AME states, and
showed the non-existence of approximate AME states for certain parameters.

In this paper, we will continue the research on the non-existence of approximate
$k$-uniform states. The shadow bound \cite{Rains1998Shadow,Shi2025} is a
well-studied bound on general $k$-uniform states, extending the bounds by the
shadow inequality for AME states. Naturally, we aim to extend the shadow bound
to approximate $k$-uniform states, and thus derive new results on the
non-existence of approximate $k$-uniform states. Our constributions can be
summarized as follows.
\begin{enumerate}[label=(\arabic*)]
\item We incorporate the $\epsilon$-approximate uniformity condition into the
framework of shadow bounds and formulate a linear programming problem concerning
approximate $k$-uniform states. For a class of particularly chosen parameters,
we manage to explicitly solve the linear programming problem concerning
approximate $k$-uniform states, and derive bounds on $\epsilon$ for
$\epsilon$-approximate $k$-uniform states to exist.
\item It turned out that the development of the shadow bounds for approximate
$k$-uniform states, will rely on the corresponding shadow bounds for exact
$k$-uniform states. For $q=2,3$, the shadow bounds for exact $k$-uniform states
has been shown in the literature \cite{Rains1998Shadow,Shi2025}. But this is not
the case for $q=4$. In this paper, we also show the conjectured shadow bounds on
exact $k$-uniform states in ququart systems \cite[Conjecture 9]{Shi2025}, which
will also be a crucial step to the shadow bounds for approximate $k$-uniform states.
\end{enumerate}
This paper is organized as follows. In \cref{sec:preliminary1,sec:preliminary2},
we introduce basic notions and results concerning $k$-uniform states and
approximate $k$-uniform states, where we also review the approach to the shadow
bound developed in \cite{Rains1998Shadow,Shi2025}, and explain our idea to
extend the shadow bound to approximate $k$-uniform states.
\autoref{sec:approximate_shadow,sec:pf_optimal_value} are devoted to the shadow
bound for approximate $k$-uniform states. Main results are recorded in
\cref{sec:approximate_shadow}, while technical lemmas are shown in
\cref{sec:pf_optimal_value}. Finally, we conclude this paper in
\cref{sec:conclusion}.

\section{Preliminary on $k$-Uniform States}
\label{sec:preliminary1}
In this section, we introduce basic notations and  known bounds of
 $k$-uniform states. We also review quantum
enumerators and the approach to shadow bounds developed in
\cite{Rains1998Shadow,Shi2025}.

A pure state $\ket{\psi} \in (\CC^q)^{\otimes n}$ is an \emph{(exact)
$k$-uniform state}, if all of its $k$-party reduced density matrices are
maximally mixed. That is, by denoting $\rho \coloneq\ketbra{\psi}$ as the density matrix, the reduced density matrix over the subsystems
  \[\rho_T \coloneq \tr_{T^\complement}(\rho) =
\frac{I}{q^{k}}\] for all $T \subset [n] \defeq \setnd{1,2,\dots,n}$
with $\card{T} = k$, where $T^\complement$ is the complement of $T$ in $[n]$.

\subsection{Known Bounds on $k$-uniform States}
\label{subsec:known_bounds}

For given $n,q$, let $k(n,q)$ denote the largest $k$ such that there exists a
$k$-uniform state in $(\CC^q)^{\otimes n}$.
%Bounds on $k(n,q)$ have been
%extensively studied in the literature, and we recall known upper bounds on
%$k(n,q)$ in this section.
By Schmidt decomposition or the quantum Singleton bound
\cite{Grassl2022}, we have that
\begin{equation}
	\label{eqn:Singleton}
k(n,q) \le \floor{n/2}.
\end{equation}

When $k(n,q) = \floor{n/2}$, an $\floor{n/2}$-uniform state in $(\CC^q)^{\otimes
n}$ is also known as an \emph{absolutely maximally entangled (AME) state},
denoted as $\AME(n,q)$. Scott \cite{Scott2004} further improved the quantum
Singleton bound by $1$, i.e, showed the nonexistence of $\AME(n,q)$ when $n$ is
large compared to the local dimension $q$. Recently, Scott's bound has been
improved for $n$ of various magitude \cite{Ning2025LP,Zeng2026ScottType}, which
we summarize below.
\begin{theorem}[generalized Scott's bound \cite{Scott2004,Ning2025LP,Zeng2026ScottType}]
	\label{theorem:generalized_Scott}
For integer $l \ge 0$, we have $k(n,q) \le \floor{n/2}-l-1$ if
$$n > \begin{cases}
2(l+1)q^2 + 2(l-1), & n \text{ even}, \\
2(l+1)q^2 + 2(l+1)q + 2l-1, & n \text{ odd}.
\end{cases}$$
\end{theorem}
%For $l = 1$, \autoref{theorem:generalized_Scott} recovers exactly the original bound of
%Scott \cite{Scott2004}.
Asymptotically, \autoref{theorem:generalized_Scott} reads as
$$\frac{k(n,q)}{n} \le \begin{cases}
	\frac{q^2}{2(q^2+1)} + O(1/n), & n \text{ even}, \\
	\frac{q^2+q}{2(q^2+q+1)} + O(1/n), & n \text{ odd}.
\end{cases}$$
for fixed $q \ge 2$ and $n \to \infty$.

For any integers $a \le b$, we write $[a,b] \defeq \setnd{a,a+1,\dots,b}$. For
$q = 2,3$, shadow bounds provide with stronger upper bounds on $k(n,q)$ than the
generalized Scott's bounds.
\begin{theorem}
	\label{theorem:Rains}
\begin{itemize}
  \item[(1)] (Rains' shadow bound \cite{Rains1998Shadow})
  For any $m \ge 0$, we have
  $$k(n,2) \le
	\begin{cases}
		2m + 1, & n \in [6m,6m+4], \\
		2m + 2, & n = 6m + 5.
	\end{cases}
	$$
  \item[(2)] (Shi et al. \cite{Shi2025})
  For $m \ge 1$ and $n \notin \setnd{23,37,51}$, we have
	$$
	k(n,3) \le \begin{cases}
		6m-1, & n \in [14m-4,14m-1], \\
		6m+1, & n \in [14m,14m+4], \\
		6m+3, & n \in [14m+5,14m+9].
	\end{cases}
	$$
\end{itemize}
\end{theorem}
Shi et al. \cite{Shi2025} also raised the following conjecture \cite[Conjecture 9]{Shi2025}
concerning the shadow bounds for $q = 4$, and verified its correctness for small $n$
with numerical methods (see \cite[Table II]{Shi2025}).
\begin{conjecture}[Shi et al. {\cite[Conjecture 9]{Shi2025}}]
	\label{conj:q_4}
  For $m \ge 2$ and $n \neq 38$, we have
  $$
  k(n,4) \le
	\begin{cases}
		8m - 5, & n \in [17m-12,17m-9], \\
		8m - 3, & n \in [17m-8,17m-5], \\
		8m - 1, & n \in [17m-4,17m-1], \\
		8m + 1, & n \in [17m,17m+4].
	\end{cases}$$
\end{conjecture}
Note that if \autoref{conj:q_4} is true, it is stronger than the generalized Scott's bounds when $q=4$. For
$q=5$, there is also a conjectured shadow bound in \cite[Conjecture 9]{Shi2025},
but weaker than the generalized Scott's bound. For $q \ge 6$, it seems that
the approach of shadow bounds in \cite{Rains1998Shadow,Shi2025} fails and numerical results
provide bounds even weaker than the quantum Singleton bound, which means there is no need to extend the shadow bound for $q \ge 5$.
%For this reason, we
%only focus on the generalization of shadow bounds to approximate $k$-uniform
%states for $q = 2,3,4$.

%
%Recall that $\floor{n/2}$-uniform states in $(\CC^q)^{\otimes n}$ are also known
%as absolutely maximally entangled (AME) states, denoted as $\AME(n,q)$. AME
%states reaches the quantum Singleton bound in \autoref{eqn:Singleton}. Huber et
%al. \cite{Huber2018AME} have shown the non-existence of certain AME states with
%the shadow inequality. For a quantum state $\rho$, the shadow inequality is given by
%\cite{Rains2000}
%\begin{equation}
%	\label{eqn:shadow_inequality}
%	s_T(\rho) \coloneq \sum_{S \subset [n]}(-1)^{\card{S \cap T}}\tr \rho_S^2 \ge 0,
%	\quad \forall T \subset [n].
%\end{equation}
%If $\rho$ is $\AME(n,q)$, we have $\tr \rho_S^2 =
%\frac{1}{q^{\min(\card{S},n-\card{S})}}$. Substituting these values into
%\autoref{eqn:shadow_inequality}, we have
%\begin{equation}
%	\label{eqn:shadow_inequlity_AME}
%s_T(\rho) = \sum_{t=0}^n\sum_{u=0}^{\card{T}}(-1)^u\binom{\card{T}}{u}\binom{n-\card{T}}{t-u}\frac{1}{q^{\min(t,n-t)}}.
%\end{equation}
%Note that $s_T(\rho)$ depends only on $n,q$ and $\card{T}$, when $\rho$ is an
%AME state. So, we define $s_h(n,q)$ to be the right-hand-side of
%\autoref{eqn:shadow_inequlity_AME}, where $h = \card{T} \in [0,n]$.
%Equivalently, if $s_h(n,q) < 0$ for some $h \in [0,n]$, then AME states in
%$(\CC^q)^{\otimes n}$ do not exist. With this approach, Huber et al.\cite{Huber2018AME} further showed the non-existence of certain AME states,
%which were not covered by Scott's bound.

\subsection{Quantum Enumerators}
In this section, we review the theory of quantum enumerators which is crucial to
the development of shadow bounds. Our notation mainly follows \cite{Huber2018AME,Rains1998QuantumWeight,Rains1999QuantumShadow}.
%We will focus on the quantum enumerators of a
%pure state, and our notation mainly follows \cite{Huber2018AME}. We also refer
%to \cite{Rains1998QuantumWeight,Rains1999QuantumShadow}.

Let $\setnd{e_a}_{a \in [q^2]}$, with $e_1=I$, be an
orthogonal error basis acting on $\CC^q$, such that $\tr(e_a^\dagger e_b) = q\delta_{a,b}$. Consider
the set $\EE$ consisting of all $n$-fold tensor products of elements from this
error basis. Thus, every $E\in\EE$ is of the form
\[
    E=e_{a_1}\otimes e_{a_2}\otimes\cdots\otimes e_{a_n},
\]
where $a_1,\dots,a_n\in [q^2]$. It follows that $\EE$ forms an orthogonal
error basis acting on $(\CC^q)^{\otimes n}$.
For $E \in \EE$, let $\wt(E)$ denote the weight of $E$, that is the number of
tensor factors in $E$ not equal to the identity.

Let $\ket{\psi} \in (\CC^q)^{\otimes n}$ be a pure state, and
$\rho=\ketbra{\psi}$ denote its density matrix. The \emph{quantum weight
enumerator} of $\ket{\psi}$ is defined by
\begin{equation}
	\label{eqn:def_weight_enumerator}
 A(x,y) \defeq \sum_{r=0}^n A_r(\rho) x^{n-r}y^r  \text{ with } A_r(\rho) \defeq \sum_{\wt(E)=r} \tr(E\rho)\tr(E^\dagger\rho), \quad r \in [0,n].
\end{equation}
%where the sum ranges over all elements $E\in\EE$ of weight $r$. 
As $\rho$ is a
pure state, $A(x,y)$ is invariant under the quantum MacWilliams transform
\cite{Shor1997,Huber2018AME}
\begin{equation}
	\label{eqn:MacWilliams_invariant}
    A(x,y)
    =
    A\qty(
        \frac{x+(q^2-1)y}{q},
        \frac{x-y}{q}
    ).
\end{equation}
Moreover, if $\ket{\psi}$ is $k$-uniform, then by \cite{Huber2018AME}
\begin{equation}
	\label{eqn:cond_vanish}
A_0(\rho) = 1, \quad A_1(\rho)=A_2(\rho)=\cdots=A_k(\rho)=0,
\end{equation} which are independent of $\rho$.
%When $\ket{\psi}$ is a stabilizer state and $\EE$ is chosen to be the
%corresponding generalized Pauli error basis, $A(x,y)$ admits a combinatorial
%interpretation as the weight enumerator of the stabilizer group
%\cite{Rains1999QuantumShadow}.

Next, we recall the \emph{quantum shadow enumerator}. %associated with $\rho = \ketbra{\psi}$
 For a quantum state $\rho$, the shadow inequality is given by
\cite{Rains2000}
\begin{equation}
	\label{eqn:shadow_inequality}
	s_T(\rho) \coloneq \sum_{S \subset [n]}(-1)^{\card{S \cap T}}\tr \rho_S^2 \ge 0,
	\quad \forall ~T \subset [n].
\end{equation}
Then the shadow enumerator \cite{Huber2018AME,Rains1999QuantumShadow}
 is defined as
\begin{equation}
	\label{eqn:def_shadow_enumerator}
S(x,y) = \sum_{t=0}^nS_t (\rho) x^{n-t}y^t  \text{ with }S_t(\rho): = \sum_{\card{T} = t}s_{T^\complement}(\rho), \quad t \in [0,n],
\end{equation}
%where the sum ranges over all subsets $T \subset [n]$ of size $t$, and
%$s_{T^\complement}(\rho)$ is defined in \autoref{eqn:shadow_inequality}. The
%quantum shadow enumerator
which is related to the quantum weight enumerator by
\cite{Huber2018AME}
\begin{equation}
	\label{eqn:weight_to_shadow}
	S(x,y) = A\qty(\frac{(q-1)x+(q+1)y}{q},\frac{y-x}{q}).
\end{equation}
By the shadow inequality \autoref{eqn:shadow_inequality}, we have $S_t (\rho)\ge 0$
for all $t \in [0,n]$. If $\rho$ is an $\AME(n,q)$, we have $\tr \rho_S^2 =
\frac{1}{q^{\min(\card{S},n-\card{S})}}$. Hence $s_T$ and $S_t$ are independent of $\rho$, and denote $s_T$ by $s_{|T|}(n,q)$. Then
\begin{equation}
	\label{eqn:shadow_inequlity_AME}
s_t(n,q) = \sum_{s=0}^n\sum_{u=0}^{t}(-1)^u\binom{t}{u}\binom{n-t}{s-u}\frac{1}{q^{\min(s,n-s)}}\geq 0
\end{equation} for any $t\in [0,n]$ if an $\AME(n,q)$ exists.
 Huber et al.\cite{Huber2018AME}  used this  shadow inequality for the nonexistence of certain AME states not covered by Scott's bound.
%Moreover, as $\rho = \ketbra{\psi}$ is a pure state, we have
%\cite{Huber2018AME} $S_{n-t} = 0$ for odd $t \in [0,n]$. Finally, if
%$\ket{\psi}$ is a stabilizer state and $\EE$ is the corresponding generalized
%Pauli error basis, $S(x,y)$ admits a combinatorial interpretation as the weight
%enumerator of the shadow code associated with the stabilizer group, viewed as
%an additive code \cite{Rains1999QuantumShadow}.

\subsection{The Approach to the Shadow Bounds}
\label{subsec:review_shadow}
In this section, we review the approach to the shadow bounds on $k$-uniform
states (\autoref{theorem:Rains}) developed in \cite{Rains1998Shadow,Shi2025}. For simplicity, we omit the variable $\rho$ in the weight enumerator and shadow enumerator when it is clear.
%Later we will modify this approach to derive bounds on approximate $k$-uniform states.

Let $\rho = \ketbra{\psi}$ be a pure state over $(\CC^q)^{\otimes n}$ and
$A(x,y) = \sum_{r=0}^n A_rx^{n-r}y^r$ be the  quantum weight
enumerator of $\ket{\psi}$.
Since $A(x,y)$ is invariant under the quantum MacWilliams transform as in
\autoref{eqn:MacWilliams_invariant}, by a Gleason-type theorem
\cite{MacWilliams1972Gleason}, $A(x,y)$ is a polynomial in $x+(q-1)y$ and
$y(x-y)$. So we may write (see \cite[Eq. (16)]{Shi2025})
\begin{equation}
	\label{eqn:Gleason_A}
	A(x,y) = \sum_{i=0}^{\floor{n/2}}c_i(x+(q-1)y)^{n-2i}(y(x-y))^i,
\end{equation}
for some $c_i=c_i(\rho) \in \RR, i \in [0,\floor{n/2}]$. Compairing the coefficients of
\autoref{eqn:Gleason_A} and the weight enumerator, we have
\begin{equation}
	\label{eqn:A_to_c}
	c_i = \sum_{r=0}^i \alpha_{i,r}A_r, \quad 0 \le i \le \floor{n/2},
\end{equation}
where  $\alpha_{i,r}$ can be computed as in the following lemma.
\begin{lemma}
    \label{lemma:alpha_value}
For $1 \le i \le \floor{n/2}$ and $0 \le r \le i$, we have
\[
\alpha_{i,r}=\frac{1}{i}[y^{i-r}]\qty(r+(q-1)(r-n)y)(1+(q-1)y)^{-(n+1-2i)}(1-y)^{-i}.
\]In particular, $\alpha_{i,i}=1.$
\end{lemma}
The notation $[y^l]f(y)$ in \cref{lemma:alpha_value} denotes the coefficient of
$y^l$ in the formal Laurent series $f(y)$ (see Appendix
\ref{appsec:pf_alpha_value} for more details). The proof of
\autoref{lemma:alpha_value} is a standard application of the Lagrange-B\"urmann
formula \cite{LagrangeBurmann}, for which the details can be found in Appendix
\ref{appsec:pf_alpha_value}. Special cases of \autoref{lemma:alpha_value} has
been proved in \cite{Rains1998Shadow,Shi2025} by a similar way to
deduce \autoref{theorem:Rains}.
% {\color{red}It
%is important to note that $\alpha_{i,r}$ depends only on $n$, $q$, $i$, $r$,
%but does not depend on the state $\rho$, and we also write $\alpha_{i,r}(n,q)
%\coloneq \alpha_{i,r}$ to emphasize this dependence.}
%It is easy to see that $\alpha_{i,i} = 1$ for $i \in [0,\floor{n/2}].$
%%\begin{equation}
%%	\label{eqn:alpha_diagonal}
%%\alpha_{i,i} = 1, \quad i \in [0,\floor{n/2}].
%%\end{equation}
%For $i \in [1,\floor{n/2}]$, $\alpha_{i,0}$ can be expressed as
%(see \cite[Lemma 5]{Shi2025})%Appendix B and
%\begin{equation}\label{eqn:alphai02}
%\begin{aligned}
%	\alpha_{i,0} %&= -\frac{n(q-1)}{i}[y^{i-1}](1+(q-1)y)^{-(n+1-2i)}(1-y)^{-i} \\
%	&= -\frac{n(q-1)}{i} \sum_{t=0}^{i-1}(1-q)^t \binom{n-2i+t}{n-2i}\binom{2i-2-t}{i-1}.
%\end{aligned}
%\end{equation}
It is important to note that $\alpha_{i,r}$ depends only on $n$, $q$, $i$, $r$,
but does not depend on the state $\rho$. We write $\alpha_{i,r}(n,q) \coloneq
\alpha_{i,r}$ to emphasize this dependence. If we assume that $\rho =
\ketbra{\psi}$ is $k$-uniform, combining \autoref{eqn:cond_vanish} and
\autoref{eqn:A_to_c}, we have
\begin{equation}
	\label{eqn:exact_eq}
c_i = \alpha_{i,0}(n,q), \quad i \in [0,k],
\end{equation}
which is independent on $\rho$. Note that this is not true for general $\rho$.

%where $[y^i]f(y)$ denotes the coefficient of $y^i$ in the formal power series
%$f(y)$ (see \autoref{appsec:pf_alpha_value} for more details).

On the other hand, by \autoref{eqn:weight_to_shadow} and
\autoref{eqn:Gleason_A}, we have
\begin{equation}
	\label{eqn:Gleason_S}
	S(x,y) = \sum_{i=0}^{\floor{n/2}}(-1)^ic_i2^{n-2i}q^{-i}y^{n-2i}(x^2-y^2)^i.
\end{equation}
Comparing the coefficients of \autoref{eqn:Gleason_S} and the shadow enumerator, we have \cite[Lemma 6]{Shi2025}
\begin{equation}
	\label{eqn:ci}
c_i = (-1)^{i}2^{2i-n}q^i \sum_{t=0}^{\floor{n/2}-i}
\binom{\floor{n/2}-t}{i}S_{2t + (n \bmod 2)}, \quad i \in [0,\floor{n/2}].
\end{equation}
As $S_t \ge 0$ for all $t \in [0,n]$, we have
\begin{equation}
	\label{eqn:sign}
	(-1)^ic_i \ge 0, \quad i \in [0,\floor{n/2}].
\end{equation}
Thus we have the following key lemma from \cite{Shi2025} by combining
\cref{eqn:exact_eq,eqn:sign}.
%{\color{red}\cref{eqn:exact_eq,eqn:sign}.}

%
%Note that the original definition of $c_i$ in \autoref{eqn:Gleason_A} or
%\autoref{eqn:A_to_c} depends on $\rho$, and we write $c_i(\rho) \coloneq c_i$ to
%emphasize this dependence. But \autoref{eqn:exact_eq} implies that, for $i \in
%[0,k]$, $c_i(\rho) = \alpha_{i,0}(n,q)$ only depends on $n$, $q$, $i$, when
%$\rho$ is $k$-uniform.
%
%In principle, a violation to \autoref{eqn:exact_eq} shows the non-existence of $k$-uniform states in
%$(\CC^q)^{\otimes n}$, which we summarize in the following lemma.
\begin{lemma}[Key Lemma to the Shadow Bounds{\cite[Lemma 7]{Shi2025}}]
	\label{lemma:key}
If $(-1)^i \alpha_{i,0}(n,q) < 0$ for some $i \in [1,\floor{n/2}]$, then
$i$-uniform states in $(\CC^q)^{\otimes n}$ do not exist, and thus $k(n,q) \le
i-1$.
\end{lemma}
Define
\begin{equation}
	\label{eqn:in2}
i(n,2) \coloneq \begin{cases}
	2m+2, & n \in [6m,6m+4], \\
	2m+4, & n = 6m+5.
\end{cases}
\end{equation}
and
\begin{equation}
    \label{eqn:in3}
i(n,3) \coloneq \begin{cases}
6m, & n \in [14m-4,14m-1], \\
6m+2, & n \in [14m,14m+4], \\
6m+4, & n \in [14m+5,14m+9].
\end{cases}
\end{equation}
Then $\alpha_{i(n,q),0}(n,q) <
0$ when $q=2$ by \cite{Rains1998Shadow},  and when $q=3$ for $m \ge 1$
and $n \notin \setnd{23,37,51}$ by \cite{Shi2025}.  By \cref{lemma:key}, we have  $k(n,q) \le i(n,q)-1$, that is \cref{theorem:Rains} except the case $q=2$ and $n = 6m+5$, which needs further analysis \cite{Rains1998Shadow}.

%For the case $n \in [6m,6m+4]$, it can be shown that $\alpha_{i(n,2),0}(n,2) <
%0$ \cite{Rains1998Shadow}, thus deriving the bound $k(n,2) \le i(n,2)-1 = 2m+1$,
%as in \autoref{theorem:Rains} (1). For the case $n = 6m+5$, we have
%$(-1)^{2m+3}\alpha_{2m+3,0} > 0$ which does not violate \autoref{eqn:exact_eq},
%and the bound $k(6m+5,2) \le 2m+2$ in \autoref{theorem:Rains} was shown through
%further analysis \cite{Rains1998Shadow}. But, it can be shown that
%$\alpha_{2m+4,0}(6m+5,2) < 0$, resulting in a weaker bound that $k(6m+5,2)
%\le 2m+3$.
%
%For $q=3$, let

%It was shown in \cite{Shi2025} that $\alpha_{i(n,3),0}(n,3) < 0$ for $m \ge 1$
%and $n \notin \setnd{23,37,51}$, deriving the shadow bounds for $q = 3$ in
%\autoref{theorem:Rains}.

Further, by \cref{lemma:key}, to prove \cref{conj:q_4}, it suffices to show
$\alpha_{i(n,4),0}(n,4) < 0$ with
\begin{equation}
    \label{eqn:in4}
    i(n,4) \coloneq
    \begin{cases}
		8m - 4, & n \in [17m-12,17m-9], \\
		8m - 2, & n \in [17m-8,17m-5], \\
		8m , & n \in [17m-4,17m-1], \\
		8m + 2, & n \in [17m,17m+4].
	\end{cases}
\end{equation}
%We will show in this paper that $\alpha_{i(n,4),0} < 0$, which implies the
%conjectured shadow bounds for $q=4$ in \autoref{conj:q_4}.

%The main difficulty to the shadow bounds in \autoref{theorem:Rains} using
%\autoref{lemma:key} lies in determining the sign of $\alpha_{i(n,q),0}$. For
%$q=2$, $\alpha_{i(n,2),0}$ admits a relatively simple closed-form expression
%\cite{Rains1998Shadow}, which makes its sign comparatively easy to be
%determined. But this is no longer the case when $q > 2$. For $q=3$, Shi et al.
%\cite{Shi2025} derived a recurrence relation for $\alpha_{i(n,3),0}$ with the
%aid of Zeilberger's algorithm, which enabled them to determine the sign.
%Unfortunately, the approach of Shi et al. does not extend effectively to $q=4$,
%as the recurrence produced by Zeilberger's algorithm becomes too complicated to
%analyze.
%
%In this paper, we take a different approach by expressing $\alpha_{i(n,q),0}$ in
%terms of a certain integral. By deriving suitable estimates for this integral,
%we are able to determine the sign of $\alpha_{i(n,4),0}$, and thereby prove
%\autoref{conj:q_4}.

\section{Preliminary on Approximate $k$-Uniform States}
\label{sec:preliminary2}

In this section, we introduce  the notion of
approximate $k$-uniform states proposed in \cite{guo2025approximate}, 
and explain our main idea on the generalization
of the shadow bounds to approximate $k$-uniform states.

%Motivated by the fact that $k$-uniform states cannot be perfectly realized in
%physical experiments and $k$-uniform states of certain parameters do not exist,
%the authors in \cite{guo2025approximate} introduced the  general notion of
%approximate $k$-uniform states.

A pure state $\ket{\psi} \in (\CC^q)^{\otimes n}$ is an
\emph{$\epsilon$-approximate $k$-uniform state} \cite{guo2025approximate}, if 
all $k$-party reduced density
matrices of $\rho=\ketbra{\psi}$ are at distance at most $\epsilon$ from the maximally mixed
state $\frac{I}{q^{k}}$, that is, under the Hilbert-Schmidt norm $\norm{A}^2 = {\tr(A^\dagger A)}$,
\begin{equation}
	\label{eqn:norm_def_approximate}	
\norm{\rho_T - \frac{I}{q^{k}}} \le \epsilon
\end{equation}
for all $T \subset [n]$ with $\card{T} = k$. Equivalent, $\ket{\psi}$ is an
$\epsilon$-approximate $k$-uniform state if
\begin{equation}
	\label{eqn:ultrac}
 \frac{1}{q^{k}} \le\tr(\rho_T^2) \le
\frac{1}{q^{k}} + \epsilon^2
\end{equation}
for all $T \subset [n]$ with $\card{T} =
k$. Note that $\tr(\rho_T^2)=\frac{1}{q^{k}}$ if and only if $\rho_T= 
\frac{I}{q^{k}}$, i.e, $\ket{\psi}$ is an exact $k$-uniform state. 
Moreover, if $\rho$ is $\epsilon$-approximate $k$-uniform state in 
$(\CC^q)^{\otimes n}$, then it  
is automatically a $(\sqrt{q}\epsilon)$-approximate $(k-1)$-uniform 
state in $(\CC^q)^{\otimes n}$ \cite{guo2025approximate}, that is 
\begin{equation}
	\label{eqn:propagation}
\frac{1}{q^{\card{T}}} \le \tr(\rho_T^2) \le 
\frac{1}{q^{\card{T}}} + q^{k-\card{T}}\epsilon^2
\end{equation}
for all $T \subset [n]$ with $\card{T} \le k$.

\subsection{ Easy Bounds for Approximate $k$-Uniform States}
 We first give a Singleton-type bound for approximate $k$-uniform states.
%We note that this bound can be extended to approximate $k$-uniform states
%straightforwardly.
\begin{theorem}\label{thm:sgtbound}
For an $\epsilon$-approximate $k$-uniform state $\rho = \ketbra{\psi}$ in
$(\CC^q)^{\otimes n}$, we have
$$
\epsilon^2 \ge \max \setnd{0, \frac{1}{q^{n-k}} - \frac{1}{q^k}}.
$$
Moreover, when $k > n/2$, $\rho$ is $\epsilon$-approximate $k$-uniform
with $\epsilon^2 = \frac{1}{q^{n-k}} - \frac{1}{q^k}$ if and only if $\rho$ is
$(n-k)$-uniform.
\end{theorem}
\begin{proof}
If $k \le n/2$, $\max \setnd{0,\frac{1}{q^{n-k}} - \frac{1}{q^k}} = 0$, and the
bound holds trivially. Assume $k > n/2$. For $T \subset [n]$ with $\card{T} =
k$, by Schmidt decomposition, $\rho_T$ and $\rho_{T^\complement}$ share the same
non-zero eigenvalues. Thus, by definition, we have
$$
\epsilon^2 + \frac{1}{q^k} \ge \tr(\rho_T^2) = \tr(\rho_{T^\complement}^2) \ge \frac{1}{q^{n-k}},
$$ where the second inequality is by Cauchy–Schwarz inequality.
Then we have
$$
\epsilon^2 \ge \frac{1}{q^{n-k}} - \frac{1}{q^k}.
$$

Suppose $\rho$ is $\epsilon$-approximate $k$-uniform with $\epsilon^2 =
\frac{1}{q^{n-k}} - \frac{1}{q^k}$ and $k > n/2$. Then, for $T \subset [n]$ with
$\card{T} = k$, we have
$$
\frac{1}{q^{n-k}} \le \tr(\rho_{T^\complement}^2)= \tr(\rho_T^2) \le
\frac{1}{q^{k}} + \epsilon^2 = \frac{1}{q^{n-k}}.
$$
So $\tr(\rho_{T^\complement}^2)=\frac{1}{q^{n-k}}$, which implies
$\rho_{T^\complement} = \frac{I}{q^{n-k}}$, and $\rho$ is $(n-k)$-uniform.
Conversely, if $\rho$ is $(n-k)$-uniform with $k > n/2$, for $T \subset [n]$
with $\card{T} = k$, we have
$$
\tr(\rho_T^2) = \tr(\rho_{T^\complement}^2) = %\tr\qty(\frac{I_{T^\complement}}{q^{n-k}})^2 =
\frac{1}{q^{n-k}} = \frac{1}{q^k} + \frac{1}{q^{n-k}} - \frac{1}{q^k}.
$$
So, $\rho$ is $\epsilon$-approximate $k$-uniform with $\epsilon^2 = \frac{1}{q^{n-k}} - \frac{1}{q^k}$.
\end{proof}

By \cref{thm:sgtbound}, when $k>n/2$, there does not exist
$\epsilon$-approximate $k$-uniform states with $\epsilon^2 < \frac{1}{q^{n-k}} -
\frac{1}{q^k}$. When $k=\floor{n/2}$, that is, approximate AME states,  Guo et
al. \cite{guo2025approximate} used the shadow inequality to give the following
nonexistence result.
\begin{theorem}[\cite{guo2025approximate}]
	\label{theorem:Guo}
If $\AME(n,q)$ does not exist due to the violation of the shadow inequality in
\autoref{eqn:shadow_inequlity_AME}, i.e., $s_t(n,q) < 0$ for some $t \in [0,n]$,
then $\epsilon$-approximate $\AME(n,q)$ does not exist for $\epsilon^2 <
\frac{-s_t(n,q)}{f(n,q,h)}$, where
$$
f(n,q,h) \coloneq \sum_{t=0}^{\floor{h/2}} \sum_{u=0}^{n-h}\binom{h}{2t}\binom{n-h}{u}
q^{2 \cdot \max\qty(\floor{n/2}-(2t+u),2t+u-\ceil{n/2})}.
$$
\end{theorem}
For example, we have $s_4(4,2) = -1/2$, indicating that $\AME(4,2)$ does
not exist. So by \cref{theorem:Guo}, $\epsilon$-approximate $\AME(4,2)$
does not exist for $\epsilon < \sqrt{-s_4(4,2)/f(4,2,4)}= \sqrt{1/76}\approx 0.114$.
As another example, we have $s_8(8,2) = -13/8$, indicating that $\AME(8,2)$ does not
exist. Also, $f(8,2,8) = 1478$ and then $\epsilon$-approximate $\AME(8,2)$ does not exist
for $\epsilon < \sqrt{13/11824}\approx 0.033$.

\subsection{Approach to the Shadow Bounds for Approximate $k$-Uniform States}\label{sec:sdapprox}
Now we extend the approach to the shadow bounds from exact  $k$-uniform
states to approximate  $k$-uniform
states and explain our main ideas.

By \autoref{eqn:sign}, we have $(-1)^ic_i(\rho) \ge 0$ for all $i \in
[0,\floor{n/2}]$ and any pure state $\rho$. If $\rho$ is an
$\epsilon$-approximate $k$-uniform state, then the vanishing condition $A_1 =
A_2 = \dots = A_k = 0$ in \autoref{eqn:cond_vanish} which holds for exact
$k$-uniform states, does not hold anymore.
 %our Given $n,q,k,\epsilon$, the strategy to show the
%non-existence of $\epsilon$-approximate $k$-uniform states in $(\CC^q)^{\otimes
%n}$ is by contradiction. So, we first assume $\rho$ is an $\epsilon$-approximate
%$k$-uniform states in $(\CC^q)^{\otimes n}$, and derive a contradiction
%concerning the enumerators of $\rho$. In particular, we have $(-1)^ic_i(\rho)
%\ge 0$ for all $i \in [0,\floor{n/2}]$ according to \autoref{eqn:sign}.
%Basically, we will find suitable $i$ witnessing the contradiction that
%$(-1)^ic_i(\rho) < 0$.
%
%Since $\rho$ is only $\epsilon$-approximate $k$-uniform, the vanishing condition
%$A_1 = A_2 = \dots = A_k = 0$ does not hold anymore.
Thus, instead of
\autoref{eqn:exact_eq}, we have a more complex expression of $c_i$ in terms of
$\alpha_{i,r}$ and $A_r$:
\begin{equation}
\label{eqn:approx_shadow_constraint_0}
(-1)^ic_i(\rho)=(-1)^i\alpha_{i,0}+(-1)^i\sum_{r=1}^{i}\alpha_{i,r}A_r(\rho) \ge 0, \quad i \in [0,\floor{n/2}].
\end{equation}
The obstacle is that $c_i$ and $A_r$ depend on $\rho$, whose value cannot be
determined in principle. Our strategy is to find some upper bound by using the $\epsilon$-approximate $k$-uniformity,
\begin{equation}
\label{eqn:approx_boundl}
L_i(n,k,q,\epsilon) \ge (-1)^i\sum_{r=1}^{i}\alpha_{i,r}A_r(\rho),
\end{equation}
which depends only on the parameters $n,k,q,i,\epsilon$ and holds for any
$\epsilon$-approximate $k$-uniform state $\rho$. Once the upper bound $L_i$ is
established, it suffices to find suitable $i \in [0,\floor{n/2}]$, witnessing
that
\begin{equation}
\label{eqn:approx_boundl1}
(-1)^i\alpha_{i,0} + L_i(n,k,q,\epsilon) < 0,
\end{equation}
which yields the contradiction that $(-1)^ic_i(\rho) < 0$, showing that
$\epsilon$-approximate $k$-uniform states in $(\CC^q)^{\otimes n}$ do not exist.
The details of $L_i(n,k,q,\epsilon)$ will be
studied in the next section.

%Based on the above idea, we need
%to analyze the values of $\alpha_{i,r}$ for $0 \le r \le i$ and $1 \le i \le
%\floor{n/2}$. So we establish an expression for $\alpha_{i,r}$ here for later use.
%\begin{lemma}
%    \label{lemma:alpha_value}
%For $1 \le i \le \floor{n/2}$ and $0 \le r \le i$, we have
%\[
%\alpha_{i,r}=\frac{1}{i}[y^{i-r}]\qty(r+(q-1)(r-n)y)(1+(q-1)y)^{-(n+1-2i)}(1-y)^{-i}.
%\]
%\end{lemma}
%The proof of \autoref{lemma:alpha_value} is a standard application of the
%Lagrange-B\"urmann formula, which has been used in
%\cite{Rains1998Shadow,Shi2025,Ning2025LP} to show several special cases of
%\autoref{lemma:alpha_value}, and the details can be found in
%{\color{red}\autoref{appsec:pf_alpha_value}.}

\section{Shadow Bounds for Approximate $k$-Uniform States}
\label{sec:approximate_shadow}
%In this paper, we aim to consider the non-existence of approximate $k$-uniform
%states, for general $k$. We will extend the approach to the shadow bounds
%developed in \cite{Rains1998Shadow,Shi2025} to approximate $k$-uniform states,
%and derive results sharing the same style with \autoref{theorem:Guo}, that is,
%if $k$-uniform states do not exist due to the violation of the inequality
%$(-1)^{k}\alpha_{k,0}(n,q) \ge 0$, then $\epsilon$-approximate $k$-uniform
%states do not exist for $\epsilon$ not exceeding a corresponding upper bound
%(see \autoref{cor:robust_Rains_binary_0_4}, \autoref{cor:robust_Rains_binary_5}
%and \autoref{cor:qudit_robust_shadow}).

%In this section, we extend the shadow bounds to approximate $k$-uniform states.
%Suppose $\rho$ is an $\epsilon$-approximate $k$-uniform state in $(\CC^q)^{\otimes n}$,
%whose enumerators satisfy the following condition,
%\begin{equation}
%    \label{eqn:approx_shadow_constraint}
%(-1)^ic_i=(-1)^i\alpha_{i,0}+(-1)^i\sum_{r=1}^{i}\alpha_{i,r}A_r \ge 0, \quad i \in [0,\floor{n/2}].
%\end{equation}
%Our strategy is to find suitable $i \in [0,\floor{n/2}]$, and an upper bound
%$L_i(n,k,q,\epsilon) \ge (-1)^i\sum_{r=1}^{i}\alpha_{i,r}A_r$ which depends only
%on the parameters, witnessing the violation $(-1)^ic_i \le (-1)^i\alpha_{i,0} +
%L_i(n,k,q,\epsilon) < 0$ to \autoref{eqn:approx_shadow_constraint}. This
%violation shows that the hypothetical $\epsilon$-approximate $k$-uniform state
%$\rho$ does not exist.

In this section, we follow the idea in \cref{sec:sdapprox} to show the
nonexistence of approximate $k$-uniform states. First, we define an upper bound
$L_i(n,k,q,\epsilon)$ considered in \cref{eqn:approx_boundl}.

\subsection{A Linear Programming Bound $L_i(n,k,q,\epsilon)$}
To give the promised upper bound $L_i(n,k,q,\epsilon) \ge
(-1)^i\sum_{r=1}^{i}\alpha_{i,r}A_r$, we need to find how $A_r$ is affected by
the notion of approximate $k$-uniformity. We recall the unitary enumerator
of $\rho$, which bridges the notion of approximate $k$-uniformity and the
quantum weight enumerator.

The unitary enumerator \cite{Huber2018AME} of a pure state
$\rho = \ketbra{\psi}$ in $(\CC^q)^{\otimes n}$ is given by
\begin{equation}
    \label{eqn:unitary_enumerator}
A'(x,y) \coloneq \sum_{j=0}^n A_j(\rho)'x^{n-j}y^j  \text{ with } A_j'(\rho)\coloneq\sum_{\substack{T\subseteq[n]\\ \card{T}=j}} \tr(\rho_T^2), \quad j \in [0,n].
\end{equation}
The weight enumerator and the unitary enumerator are related \cite{Huber2018AME}
by
\begin{equation}
    \label{eqn:weight_unitary}
A(x,y) = A'(x-y,qy), \quad A'(x,y) = A(x+y/q,y/q).
\end{equation}
Comparing the coefficients of \autoref{eqn:weight_unitary}, we have
\begin{equation}
    \label{eqn:unitary_weight_relation}
A_r(\rho)=\sum_{j=0}^{r}(-1)^{r-j}q^j\binom{n-j}{r-j}A_j'(\rho), \quad r \in [0,n].
\end{equation}

%By definition, $A_j'$ is closely related to the notion of approximate
%$k$-uniformity. In particular,
If $\rho$ is $\epsilon$-approximate $k$-uniform with $k\le \floor{n/2}$, then
by \cref{eqn:propagation}, we have
$$
\frac{\binom{n}{j}}{q^j} \le A_j'(\rho) \le \binom{n}{j}\qty(\frac{1}{q^j}+q^{k-j}\epsilon^2),
$$
for all $j \in [0,k]$. So we may write
\begin{equation}
    \label{eqn:Delta_j_definition}
A_j'(\rho) \coloneq \frac{\binom{n}{j}}{q^j} + \Delta_j(\rho) \text{ with }0 \le \Delta_j(\rho) \le \binom{n}{j}q^{k-j}\epsilon^2, \quad  j \in [0,k].
\end{equation}
%with $0 \le \Delta_j(\rho) \le \binom{n}{j}q^{k-j}\epsilon^2$ for $j \in [0,k]$.
Note that $A_0'(\rho) = 1$ and $\Delta_0(\rho) = 0$ for any $\rho$.
Then for $r\in[k]$,
\begin{equation}\label{eq:Arho}
\begin{aligned}
A_r(\rho)&=
\sum_{j=0}^r(-1)^{r-j}q^j\binom{n-j}{r-j}\qty(\frac{\binom{n}{j}}{q^j}+\Delta_j(\rho))\\
&= \sum_{j=1}^r(-1)^{r-j}q^j\binom{n-j}{r-j}\Delta_j(\rho),
\end{aligned}
\end{equation}
where the second equality holds since $\Delta_0(\rho) = 0$ and
$$
\sum_{j=0}^r(-1)^{r-j}\binom{n-j}{r-j}\binom{n}{j} =
\sum_{j=0}^r (-1)^{r-j}\binom{n}{r}\binom{r}{j} = (-1)^r\binom{n}{r}(1-1)^r = 0.
$$
%Then,
%\begin{equation}
%    \label{eqn:Delta_A}
%A_r(\rho) = \sum_{j=0}^r(-1)^{r-j}q^j\binom{n-j}{r-j}\Delta_j(\rho).
%\end{equation}
%Substituting this expression of $A_r$ into \autoref{eqn:A_to_c}, and
So for $i\in[k]$,
\begin{equation}\label{eq:Arho11}
\begin{aligned}
\sum_{r=1}^{i}\alpha_{i,r}A_r(\rho)
&=
\sum_{r=1}^i
\alpha_{i,r}
\sum_{j=1}^r
(-1)^{r-j}q^j
\binom{n-j}{r-j}\Delta_j(\rho)\\
&=
\sum_{j=1}^i
\left(
q^j
\sum_{r=j}^i
(-1)^{r-j}
\binom{n-j}{r-j}\alpha_{i,r}
\right)
\Delta_j(\rho)\\& \eqcolon \sum_{j=1}^i\beta_{i,j}\Delta_j(\rho).
\end{aligned}
\end{equation}
%Denote
%$$
%\beta_{i,j}\coloneq q^j\sum_{r=j}^i(-1)^{r-j}\binom{n-j}{r-j}\alpha_{i,r},
%$$
%which depends only on $n,q,i,j$ for $1 \le j \le i \le k$. Then
%\[(-1)^i\sum_{r=1}^{i}\alpha_{i,r}A_r=(-1)^i\sum_{j=1}^i\beta_{i,j}\Delta_j(\rho).\]

To give an upper bound $L_i(n,k,q,\epsilon)$ of
$(-1)^i\sum_{r=1}^{i}\alpha_{i,r}A_r(\rho)$ for $i\in [k]$, we define $L_i(n,k,q,\epsilon)$ as a
linear programming bound with variables $x_j=\Delta_j$, $j\in [k]$, subject to the
constraints of $\Delta_j$ in \cref{eqn:Delta_j_definition} and $A_r\geq 0$ in \cref{eq:Arho}. That is, $L_i(n,k,q,\epsilon)$ with $i\in [k]$
denotes the optimal value of the following linear program:
\begin{align}
&\operatorname{maximize}&& (-1)^i \sum_{j=1}^i \beta_{i,j}x_j \label{eqn:def_L}\\
&\operatorname{subject\ to}&& \sum_{j=1}^r(-1)^{r-j} q^j\binom{n-j}{r-j}x_j\ge 0,\qquad r \in [k],
\label{eqn:def_L_c1}\\
&&&0\le x_j\le\binom{n}{j}q^{k-j}\epsilon^2,\qquad j \in [k].\label{eqn:def_L_c2}
\end{align}
In particular, if $\rho$ is an $\epsilon$-approximate $k$-uniform state in
$(\CC^q)^{\otimes n}$, then $(x_1,\dots,x_k) =
(\Delta_1(\rho),\dots,\Delta_k(\rho))$ is a feasible solution of the linear
program in \cref{eqn:def_L,eqn:def_L_c1,eqn:def_L_c2}. Thus, we have 
\begin{equation}
	\label{eqn:LUpperBound}
L_i(n,k,q,\epsilon) \ge (-1)^i\sum_{j=1}^r \alpha_{i,j}\Delta_j(\rho).
\end{equation}

\subsection{Explicit form of $L_i(n,k,q,\epsilon)$}
Observe that the linear program in
\cref{eqn:def_L,eqn:def_L_c1,eqn:def_L_c2} is defined over a bounded polyhedron,
whose optimal value is achieved at one of the extreme points of the polyhedron
\cite[Chapter 2]{LPBook}. In the following lemma, by changing variables, we transform this
linear program to an equivalent
one over a polyhedron whose extreme points can be easily determined,
and thus give a simplified form of $L_i(n,k,q,\epsilon)$.

%We need the following binomial transform in the proof. Consider
%the following lower-triangular matrix with binomial coefficients as entries
%$$
%B_n = \qty(\binom{u}{v})_{u,v \in [0,n]}.
%$$
%It is known that \cite{BinomialTransform} $B_n$ has inverse
%\begin{equation}
%	\label{eqn:binomial_transform}
%B_n^{-1} = \qty((-1)^{u+v}\binom{u}{v})_{u,v \in [0,n]}.
%\end{equation}

\begin{lemma}
\label{lemma:optimal_L}
Let $1\le  k\le \floor{n/2}$. Then for each $i\in [k]$,
% the optimal value of \autoref{eqn:def_L} is
$$
L_i(n,k,q,\epsilon)=
\max\setnd{0,
\max_{1\le r\le i}\setnd{(-1)^i\alpha_{i,r}\frac{\binom{n}{r}}{\binom{k}{r}}q^k\epsilon^2}
}.
$$
\end{lemma}
\begin{proof}
Consider the change of variables $\binom{n}{j}y_j \coloneq q^j x_j$ for each $j\in [k]$.
Then, the constraints in \cref{eqn:def_L_c1,eqn:def_L_c2} now read as
\begin{align}
\sum_{j=1}^r(-1)^{r-j} q^j\binom{n-j}{r-j}x_j &= \sum_{j=1}^r (-1)^{r-j}\binom{n-j}{r-j}\binom{n}{j}y_j \notag \\
&= \binom{n}{r}\sum_{j=1}^r (-1)^{r-j}\binom{r}{j}y_j \ge 0, \quad r \in [k], \label{eqn:y_c1} \\
0 &\le y_j \le q^k\epsilon^2, \quad j \in [k]. \label{eqn:y_c2}
\end{align}

Further consider the change of variables
\begin{equation}
    \label{eqn:def_v_r}
v_r\coloneq\sum_{j=1}^r(-1)^{r-j}\binom{r}{j}y_j, \quad r\in[k].
\end{equation}
By the binomial transform in \cite{BinomialTransform}, which states that the lower-triangular matrix with entries
$
\qty(\binom{u}{v})_{u,v \in [0,n]}
$ has inverse $\qty((-1)^{u+v}\binom{u}{v})_{u,v \in [0,n]},$
 we have
\begin{equation}
    \label{eqn:u_from_v}
y_j=\sum_{r=1}^j\binom{j}{r}v_r, \qquad j\in[k].
\end{equation}
So this variable substitution is invertible. The constraints in \autoref{eqn:y_c1} now read as
\begin{equation}
    \label{eqn:v_c1}
    v_r \ge 0, \quad r \in [k].
\end{equation}
Since  for every $j \in [k]$,
\[
0 \le y_j = \sum_{r=1}^j\binom{j}{r}v_r \le \sum_{r=1}^k\binom{k}{r}v_r = y_k,
\]
 the constraints in \autoref{eqn:y_c2} are equivalent to
the following single constraint
\begin{equation}
    \label{eqn:v_c2}
\sum_{r=1}^k\binom{k}{r}v_r \le q^k\epsilon^2.
\end{equation}

In summary, with the invertible change of variables $(x_1,\dots,x_k) \mapsto
(y_1,\dots,y_k) \mapsto (v_1,\dots,v_k)$, the constraints in \cref{eqn:def_L_c1,eqn:def_L_c2}
are equivalent to the constraints in \cref{eqn:v_c1,eqn:v_c2}.
We next consider the objective function in \cref{eqn:def_L}. By \cref{eq:Arho11,eqn:y_c1},
\begin{align*}
\sum_{j=1}^i\beta_{i,j}x_j
%&=
%\sum_{j=1}^i
%q^j
%\sum_{r=j}^i
%(-1)^{r-j}
%\binom{n-j}{r-j}
%\alpha_{i,r}x_j
%\\
&=
\sum_{r=1}^i
\alpha_{i,r}
\sum_{j=1}^r
(-1)^{r-j}
q^j
\binom{n-j}{r-j}x_j\\
%&=\sum_{r=1}^i
%\alpha_{i,r}
%\sum_{j=1}^r
%(-1)^{r-j}
%\binom{n}{j}
%\binom{n-j}{r-j}y_j
%\\
&=\sum_{r=1}^i
\alpha_{i,r}
\binom{n}{r}
\sum_{j=1}^r
(-1)^{r-j}
\binom{r}{j}y_j
\\
&=\sum_{r=1}^i
\alpha_{i,r}
\binom{n}{r}v_r.
\end{align*}
%Note that
%\begin{align*}
%\sum_{j=1}^r
%(-1)^{r-j}
%q^j
%\binom{n-j}{r-j}x_j
%&=
%\sum_{j=1}^r
%(-1)^{r-j}
%\binom{n}{j}
%\binom{n-j}{r-j}y_j
%\\
%&=
%\binom{n}{r}
%\sum_{j=1}^r
%(-1)^{r-j}
%\binom{r}{j}y_j
%\\
%&=
%\binom{n}{r}v_r.
%\end{align*}
%Therefore, the objective function in \cref{eqn:def_L} can be expressed by the
%new variables $(v_1,\dots,v_k)$ as
%\begin{equation}
%    \label{eqn:objective_v}
%    (-1)^i
%    \sum_{j=1}^i\beta_{i,j}x_j
%    =
%    (-1)^i
%    \sum_{r=1}^i
%    \alpha_{i,r}
%    \binom{n}{r}v_r.
%\end{equation}
So the original linear
program in \cref{eqn:def_L,eqn:def_L_c1,eqn:def_L_c2} is equivalent to the following linear program
in variables $(v_1,\dots,v_r)$:
\begin{align}
&\operatorname{maximize} && (-1)^i\sum_{r=1}^i\alpha_{i,r}\binom{n}{r}v_r \label{eqn:equiv_LP}\\
&\operatorname{subject\ to} &&  v_r \ge 0, \quad r \in [k], \label{eqn:equiv_LP_c1}\\
& &&\sum_{r=1}^k \binom{k}{r}v_r \le q^k\epsilon^2.\label{eqn:equiv_LP_c2}
\end{align}
The extreme points of the polyhedron defined by the constraints in
\cref{eqn:equiv_LP_c1,eqn:equiv_LP_c2} are given by
$$
(v_1,\dots,v_k) \in \setnd{
(0,\dots,0), \qty(\frac{q^k\epsilon^2}{\binom{k}{1}},0,\dots,0),
\qty(0,\frac{q^k\epsilon^2}{\binom{k}{2}},0,\dots,0),\dots,
\qty(0,\dots,0,\frac{q^k\epsilon^2}{\binom{k}{k}})
},
$$
among which the optimal value of \cref{eqn:equiv_LP} is achieved. We conclude that
\[
L_i(n,k,q,\epsilon)=
\max\setnd{0,
\max_{1\le r\le i}\setnd{(-1)^i\alpha_{i,r}\frac{\binom{n}{r}}{\binom{k}{r}}q^k\epsilon^2}
}, \quad 1 \le i \le k \le \floor{n/2}.
\]
\end{proof}

Next,  we determine the value
$L_i(n,k,q,\epsilon)$ explicitly when $i=k$ is even and $\alpha_{i,0} < 0$
by further analyzing the values of $\alpha_{i,r}$.
For convenience, we
restate the formula of $\alpha_{i,r}$ in \autoref{lemma:alpha_value} below,
\begin{equation}\label{eqn:alphair}
 \alpha_{i,r}=\frac{1}{i}[y^{i-r}]\qty(r+(q-1)(r-n)y)(1+(q-1)y)^{-(n+1-2i)}(1-y)^{-i}.
\end{equation}Let $F(y) \coloneq (1+(q-1)y)^{-(n+1-2i)}(1-y)^{-i}$, which is the main part of
\cref{eqn:alphair}, and let \[C_l(n, i, q) \coloneq [y^l]F(y).\]
When $n,i$ and $q$ are clear, we just write $C_l$ for short. Before giving the value of $L_i(n,k,q,\epsilon)$, we need the following lemma.

\begin{lemma}\label{lemma: Clbound}
 If $i \in [\floor{n/2}]$ is even and $\alpha_{i,0} < 0$, then $0<C_l(n, i, q) \le \binom{n-i+l}{l}$ for $l\in [0,i]$.
\end{lemma}

The proof of
\cref{lemma: Clbound} will be given in
\cref{sec:pf_optimal_value}.

\begin{lemma}
\label{lemma:optimal_value}
Let $q \in \setnd{2,3,4}$ and $i  \in [\floor{n/2}]$ be even.
Assume $\alpha_{i,0} < 0$. Then
$$
L_i(n,i,q,\epsilon) = q^i\binom{n}{i}\epsilon^2.
$$
\end{lemma}
\begin{proof}
  As $i$ is even, by \autoref{lemma:optimal_L}, we have
\begin{equation}
	\label{eqn:L_max_even}
	L_i(n,i,q,\epsilon) = q^i\epsilon^2\max\qty{
		0, \max_{1 \le r \le i}\alpha_{i,r}\frac{\binom{n}{r}}{\binom{i}{r}}
	}.
\end{equation}
%and we need to analyze the formula of $\alpha_{i,r}$.
By \cref{eqn:alphair} and setting $C_{-1}=0$, we
have
\begin{equation}
    \label{eqn:qudit_alpha_C}
\alpha_{i,i-l}=\frac{1}{i}\qty((i-l)C_l-(q-1)(n-i+l)C_{l-1}),\qquad 0\le l\le i.
\end{equation}
Since $\alpha_{i,0} < 0$, by \cref{lemma: Clbound}, $0 < C_l \le \binom{n-i+l}{l}$ for all $l \in [0,i]$. So
for $l \in [0,i]$, $\alpha_{i,i-l} \le C_l $.
%$$
%\alpha_{i,i-l} \le C_l \le \binom{n-i+l}{l}.
%$$
Thus for $1\leq r \leq i$,
$$
\alpha_{i,r}\frac{\binom{n}{r}}{\binom{i}{r}} \le
\binom{n-r}{i-r}\frac{\binom{n}{r}}{\binom{i}{r}} = \binom{n}{i}
$$with equality  achieved at $r=i$.
By \cref{eqn:L_max_even}, we conclude that
$$
L_i(n,i,q,\epsilon) = q^i\epsilon^2\binom{n}{i}.
$$
%with equality in \cref{eqn:L_max_even} achieved at $r=i=k$.
\end{proof}

%
%Note that the value of $L_i(n,k,q,\epsilon)$
%with even $i=k$ and $\alpha_{i,0} < 0$, is achieved
%by the term with $r=i=k$ as in \cref{lemma:optimal_value}.

\subsection{Shadow Bounds for Approximate $k$-Uniform States}
By \cref{lemma:optimal_value}, to get the inequality \cref{eqn:approx_boundl1},
we also need the negativity of $(-1)^i\alpha_{i,0}$ for even $i = k$, that is, $\alpha_{i,0}< 0$.
%Since $i $ is even, we need $\alpha_{i,0}(n,q) < 0$, which is
%given in the following lemma.

%With further analysis on the values of $\alpha_{i,r}$, we may determine the
%optimal value $L_i(n,i,q,\epsilon)$ for $i = i(n,q)$ as defined in
%\cref{eqn:in2,eqn:in3,eqn:in4}, for $q \in \setnd{2,3,4}$. Then, with the negativeness of
%$(-1)^i\alpha_{i,0}$, we derive the shadow bounds for approximate $k$-uniform
%states. We record these main results here, and leave the details of proofs in the following sections.

\begin{lemma}
    \label{lemma:negativeness}
Let $q \in \setnd{2,3,4}$ and $i(n,q)$ be as in \cref{eqn:in2,eqn:in3,eqn:in4}.
%Assume $i \le \floor{n/2}$.
Then for all even $i \in [i(n,q),\floor{n/2}]$, we have
$$
\alpha_{i,0}(n,q) < 0,
$$
except for $q=3$ and $n \in \setnd{4,9,23,37,51}$, or $q=4$ and $n \in \setnd{4,8,21,38}$.
\end{lemma}
%For $q=2,3$ and $i = i(n,q)$, \cref{lemma:negativeness} was essentially
%shown in \cite{Rains1998Shadow,Shi2025}.
%For the case $i \ge i(n,q)$ or $q=4$, \cref{lemma:negativeness} will be proved
%in \cref{sec:pf_optimal_value}.

The proof of \cref{lemma:negativeness} will be given
in \cref{sec:pf_optimal_value}.
We can now state the shadow bounds for approximate $k$-uniform states.
\begin{theorem}[Shadow Bounds for Approximate $k$-Uniform States]
    \label{theorem:shadow_bound_approx}

Let $\epsilon$ be a positive real number.
For $k \in [i(n,q),\floor{n/2}]$, take $i=2\lfloor k/2\rfloor$.
%$$
%i \coloneq \begin{cases*}
%	k, & k \text{ even}, \\
%	k-1, & k \text{ odd}.
%\end{cases*}
%$$
There is no $\epsilon$-approximate $k$-uniform state in $(\CC^q)^{\otimes
n}$ with
\[\epsilon^2 < \frac{-\alpha_{i,0}(n,q)}{q^k\binom{n}{i}},\]
 except for $q=3$ and $n \in \setnd{4,9,23,37,51}$, or $q=4$ and $n \in \setnd{4,8,21,38}$.
%where $n,q,i(n,q)$ are as in \cref{lemma:negativeness} so
%that $\alpha_{i,0}(n,q)<0$.
\end{theorem}
\begin{proof}
Suppose there is an $\epsilon$-approximate $k$-uniform state with
$\epsilon^2 < \frac{-\alpha_{i,0}(n,q)}{q^k\binom{n}{i}}$.
By \cref{eqn:sign}, we have $(-1)^ic_i(\rho) \ge 0$.

If $k$ is even, we have $i=k\in [i(n,q),\floor{n/2}]$ also even. By
\cref{lemma:optimal_value,lemma:negativeness},
$$
(-1)^ic_i(\rho) = c_i(\rho) \le \alpha_{i,0} + L_i(n,i,q,\epsilon) =
\alpha_{i,0} + q^i\binom{n}{i}\epsilon^2 < 0,
$$
which is a contradiction.

If $k$ is odd, $i = k-1\in [i(n,q),\floor{n/2}]$ is even. By 
\cref{eqn:propagation}, $\rho$ is
$(\sqrt{q}\epsilon)$-approximate $i$-uniform.
Again, by \cref{lemma:optimal_value,lemma:negativeness}, we have
$$
(-1)^ic_i(\rho) = c_i(\rho) \le \alpha_{i,0} + L_i(n,i,q,\sqrt{q}\epsilon) =
\alpha_{i,0} + q^k\binom{n}{i}\epsilon^2 < 0,
$$which is a contradiction.
\end{proof}
The expression for $\alpha_{i,0}$ can be complicated in general as in
\cref{lemma:alpha_value}. To illustrate how the bound in
\cref{theorem:shadow_bound_approx} behaves, we consider the asymptotic version
of \cref{theorem:shadow_bound_approx} for the case $q=2$ and
$i = i(n,2)\approx \frac{n}{3}$, where $\alpha_{i,0}$ has the following relatively
simple expression by \cref{lemma:alpha_value},
$$
-\alpha_{i,0}(n,2)=
\begin{cases}
\frac{6m+s}{2m+2}\qty(\binom{5-s}{1}\binom{3m+1}{m}+\binom{5-s}{3}\binom{3m}{m-1}+\binom{5-s}{5}\binom{3m-1}{m-2}),
& n = 6m+s, s \in [0,4], \\
\frac{6m+5}{2m+4}\qty(\binom{6}{1}\binom{3m+4}{m+1}+\binom{6}{3}\binom{3m+3}{m}+\binom{6}{5}\binom{3m+2}{m-1}), & n = 6m+5.
\end{cases}
$$
By Stirling's formula, the upper bound in \cref{theorem:shadow_bound_approx} on $\epsilon^2$ is of order
$$
\frac{-\alpha_{i,0}(n,2)}{2^i\binom{n}{i}} = \Theta\qty(3^{-n/2}).
$$
\begin{corollary} Roughly speaking, there is no $\frac{1}{3^{n/4}}$-approximate $\frac{n}{3}$-uniform state in $(\CC^2)^{\otimes
n}$ when $n$ is sufficiently large.

\end{corollary}

Finally, we note that \cref{lemma:negativeness} also implies the shadow bound
on exact $k$-uniform states for $q=4$, which proves \cref{conj:q_4}.
\begin{theorem}
For $m \ge 2$ and $n \neq 38$, we have
$$
k(n,4) \le \begin{cases}
8m - 5, & n \in [17m-12,17m-9], \\
8m - 3, & n \in [17m-8,17m-5], \\
8m - 1, & n \in [17m-4,17m-1], \\
8m + 1, & n \in [17m,17m+4].
\end{cases}
$$
\end{theorem}
\begin{proof}
The results follows from \cref{lemma:key} and \cref{lemma:negativeness}.
\end{proof}

\section{Proofs of \cref{lemma: Clbound,lemma:negativeness}}
\label{sec:pf_optimal_value}
%This section is devoted to the proof of \cref{lemma:optimal_value},
%where we assumed that $i = k \in [\floor{n/2}]$ is even and $\alpha_{i,0} < 0$,
%and the goal is to show $L_i(n,k,q,\epsilon) = q^i\binom{n}{i}\epsilon^2$.

Recall that $C_l(n, i, q) = [y^l]F(y)$ with $F(y) =(1+(q-1)y)^{-(n+1-2i)}(1-y)^{-i}$.
We first give the positivity of $C_l$ for certain $l$.

\subsection{Positivity of $C_l$ for Certain $l$}
We relate the expression of $C_l$ with the Beta function \cite[Chapter 8]{rudin1976book},
%This is achieved by noting that $C_l$ is related to the Beta function.
which is defined by
$$
B(s,t) \coloneq \int_0^1 x^{s-1}(1-x)^{t-1}\dd x,
$$
for real numbers $s,t > 0$. If $s,t$ are positive integers,
the Beta function can be expressed by factorials as \cite[Chapter 8]{rudin1976book}
\begin{equation}
	\label{eqn:beta_factorial}
B(s,t) = \frac{(s-1)!(t-1)!}{(s+t-1)!}.
\end{equation}

\begin{lemma}
	\label{lemma:qudit_even_moment}
	Let $q\ge2$ and $1\le i\le\floor{n/2}$. Then for $l
	\in [0,i]$,
\begin{equation}\label{eqn:clbeta}
  C_l(n,i,q)=\frac{\binom{n-i+l}{l}}{B(n-2i+1,i)}\int_0^1 x^{n-2i}(1-x)^{i-1}(1-qx)^l \dd x.
\end{equation}
Consequently, $C_l(n,i,q)>0$ for all even $l
	\in [0,i]$.
\end{lemma}
\begin{proof}
	Let $u=n-2i+1$ and $v= n-i+1$. Then
	%Comparing the coefficients of $y^l$ in the following identity
	\begin{multline}
		\label{eqn:F}
		F(y) = (1+(q-1)y)^{-u}(1-y)^{-i}
		=(1-y + qy)^{-u}(1-y)^{-i} \\
		= (1-y)^{-v}\qty(1+\frac{qy}{1-y})^{-u}
		=\sum_{t\ge0}(-q)^t\binom{u+t-1}{t}y^t(1-y)^{-(v+t)}.
	\end{multline}
	So
	\begin{align*}
		C_l
		&=\sum_{t=0}^l(-q)^t\binom{u+t-1}{t}
		[y^{l-t}](1-y)^{-(v+t)}\\
		&=\sum_{t=0}^l(-q)^t
		\binom{u+t-1}{t}\binom{v+l-1}{l-t}\\
		&=\binom{v+l-1}{l} \sum_{t=0}^l (-q)^t\binom{l}{t}
		\frac{\binom{u+t-1}{t}}{\binom{v+t-1}{t}}.
	\end{align*}
	By \cref{eqn:beta_factorial}, we have
	$\frac{\binom{u+t-1}{t}}{\binom{v+t-1}{t}} =\frac{B(u+t,v-u)}{
	B(u,v-u)}$. It follows that
\begin{align}
\frac{C_l}{\binom{v+l-1}{l}}&= \frac{1}{B(u,v-u)}
\sum_{t=0}^l (-q)^t\binom{l}{t}\int_0^1 x^{u+t-1}(1-x)^{v-u-1} \dd x \notag\\
&= \frac{1}{B(u,v-u)}
\int_0^1 x^{u-1}(1-x)^{v-u-1} \sum_{t=0}^l\binom{l}{t}(-qx)^t \dd x \notag \\
&= \frac{1}{B(u,v-u)}\int_0^1 x^{u-1}(1-x)^{v-u-1}(1-qx)^l \dd x.
\label{eqn:C_l_beta}
\end{align}
If $l$ is even, the integrand is non-negative for $0 \le x \le 1$ and positive
in this range except for finitely many points, and thus $C_l > 0$ for even $l$.
\end{proof}

\begin{lemma}\label{lemma:clq4} Let $q=4$, $i=i(n,4)$ and assume $i \le
\floor{n/2}$. Then, $C_{i-1}(n,i,4)>0$, except for $n \in \setnd{4,8,21,38}$.
\end{lemma}
\begin{proof}%[Proof of \cref{lemma:negativeness} for $q=4$ and $i=i(n,4)$]
Let $d=n-2i$. Write $n = 17m+s$ as in \cref{eqn:in4}, we have 
$$
d = \begin{cases}
m+s+8, & s \in [-12,-9], \\
m+s+4, & s \in [-8,-5], \\
m+s, & s \in [-4,-1], \\
m+s-4, & s \in [0,4].	
\end{cases}
$$
In each case we have $d \ge m-4$ and $8d+2 \le i$. By
\cref{lemma:qudit_even_moment}, it is equivalent to show that
	$$
	J \coloneq \int_0^1 x^d(1-x)^{i-1}(1-4x)^{i-1}\dd x>0.
	$$
	Considering the change of variables $z=1-4x$ and noting that
	$i$ is even, we have
	$$
	J=\frac{1}{4^{d+i}}\int_{-3}^1 z^{i-1}(1-z)^d(3+z)^{i-1}\dd z =
	\frac{1}{4^{d+i}}(J_1 + J_2),
	$$
	where $J_1 \coloneq \int_0^1z^{i-1}(1-z)^d(3+z)^{i-1}\dd z$ and
	$J_2 \coloneq  \int_{-3}^0z^{i-1}(1-z)^d(3+z)^{i-1}\dd z$.
	Considering the change of variables $z=-3t$ in $J_2$
	and noting that $i$ is even, we have
	$$
	J_2=-3^{2i-1}\int_0^1
	t^{i-1}(1-t)^{i-1}(1+3t)^d\dd t.
	$$
	It suffices to show that $J_1 > -J_2$.

	In the following, we only consider the case $m \ge 9$. For the rest case $m
	\le 8$, which corresponds to finitely many choices of $n$, it can be
	directly checked that $C_{i-1}(n,i,4) > 0$. Recall Jensen's inequality
	stating that, if $f(z)$ is convex for $0 \le z \le 1$, and $Z$ is a random
	variable with probability density function $P(z)$ for $0 \le z \le 1$, then
	$f(\mathbb{E}[Z]) \le \mathbb{E}[f(Z)]$, that is,
	$$
	f\qty(\int_{0}^1 zP(z) \dd z) \le \int_{0}^1 f(z)P(z) \dd z.
	$$
	Here, we take $f(z) \coloneq (3+z)^{i-1}$, which is convex for
	$0 \le z \le 1$, and
	$P(z) \coloneq \frac{z^{i-1}(1-z)^d}{B(i,d+1)}$ the probability
	density function of the Beta distribution.
	Then, by Jensen's inequality, we have
	$$
	\qty(3+\frac{B(i+1,d+1)}{B(i,d+1)})^{i-1} \le \frac{J_1}{B(i,d+1)}.
	$$
	By \cref{eqn:beta_factorial},
	$$
	\frac{B(i+1,d+1)}{B(i,d+1)}=\frac{i}{i+d+1}.
	$$
	As $m \ge 9$, we have $d \ge 5$ and $i\geq 8d+2\geq 7(d+1)$. Thus,
	\begin{align*}
		J_1
		&\geq B(i,d+1)\qty(3+\frac{i}{i+d+1})^{i-1}\\
		&\geq B(i,d+1)\qty(\frac{31}{8})^{i-1}.
	\end{align*}
	
	On the other hand, by the binomial theorem, we have
	\begin{align*}
		-J_2
		&=3^{2i-1}\sum_{j=0}^d\binom{d}{j}3^j
		\int_0^1 t^{i+j-1}(1-t)^{i-1}\dd t\\
		&=3^{2i-1}\sum_{j=0}^d
		\binom{d}{j}3^j B(i+j,i).
	\end{align*}
	For $1\leq j\leq d$, we have
	$$
	\frac{B(i+j,i)}{B(i,i)}
	=\prod_{l=0}^{j-1}\frac{i+l}{2i+l}
	\leq\qty(\frac{i+d}{2i+d})^j
	\leq\qty(\frac{9}{17})^j,
	$$
	where the last inequality follows from $i\geq 8d+2$.
	Consequently,
	\begin{align*}
		-J_2
		&\leq 3^{2i-1}B(i,i)
		\sum_{j=0}^d\binom{d}{j}\qty(\frac{27}{17})^j\\
		&=3^{2i-1}B(i,i)\qty(\frac{44}{17})^d.
	\end{align*}
	
Combining the above estimates, to show that $J_1 > -J_2$,
it suffices to show that
$$
R(i,d)\coloneq
\frac{B(i,d+1)(31/8)^{i-1}}
{3^{2i-1}B(i,i)(44/17)^d} > 1.
$$
	For every integer $h\geq 8d+2$, we have
	$$
	\frac{R(h+1,d)}{R(h,d)}
	=\frac{31}{72} \cdot \frac{4h+2}{h+d+1}>1.
	$$
	Hence,
	$$
	R(i,d)\geq R(8d+2,d).
	$$
Let $R_d\coloneq R(8d+2,d)$. It suffices to show that $R_d$ is
increasing in $d$. Thus,
$$
R(i,d) \ge R(8d+2,d) = R_d \ge R_5 > 1.
$$

Note that
$$
\frac{R_{d+1}}{R_d}=\frac{R(8d+10,d+1)}{R(8d+2,d)} =
\frac{R(8d+10,d+1)}{R(8d+10,d)}
\prod_{h=8d+2}^{8d+9}\frac{R(h+1,d)}{R(h,d)}.
$$
By the definition of $R(h,d)$, we have
$$
\frac{R(h,d+1)}{R(h,d)}
=\frac{17}{44}\cdot \frac{B(h,d+2)}{B(h,d+1)}
=\frac{17}{44}\cdot \frac{d+1}{h+d+1}.
$$
In particular, for $d\geq 5$, we have
$$
\frac{R(8d+10,d+1)}{R(8d+10,d)}
=\frac{17}{44}\cdot\frac{d+1}{9d+11}
\geq\frac{51}{1232}.
$$
On the other hand, for $h\geq 8d+2$ and $d\geq 5$,
we have
$$
\frac{4h+2}{h+d+1}\geq\frac{7}{2},
$$
since $h\geq 7d+3$. Therefore,
$$
\frac{R(h+1,d)}{R(h,d)}
=\frac{31}{72}\cdot\frac{4h+2}{h+d+1}
\geq\frac{217}{144}>\frac{3}{2}.
$$
Combining the above inequalities, we obtain
$$
\frac{R_{d+1}}{R_d}
>\frac{51}{1232}\qty(\frac{3}{2})^8
>1.
$$
Furthermore, direct calculation gives
$$
R_5
=\frac{B(42,6)(31/8)^{41}}
{3^{83}B(42,42)(44/17)^5}
>\frac{3}{2}.
$$
\end{proof}

\subsection{A proof of \cref{lemma: Clbound}}
First, we show that $C_l$ satisfies a $3$-term recursion,
through which we can show that $C_l > 0$ by induction.

%Next we show that $C_l \ge 0$ for odd $l$, under the assumption
%of \cref{lemma:optimal_value}, that $i$ is even and $\alpha_{i,0} < 0$.
%To this end, we note that $C_l$ satisfies a $3$-term recursion,
%through which we can show that $C_l \ge 0$ by induction.
%More precisely, $C_{l+1}$ can be expressed by $C_{l}$ and $C_{l-1}$.
%By induction, we assume $C_{l-1} \ge 0$ and $l-1$ is odd.
%Then, $l$ is even and $C_l \ge 0$ by \cref{lemma:qudit_even_moment}.
%Then, the sign of $C_{l+1}$ can be determined by the sign of
%$C_{l}$ and $C_{l-1}$, through the $3$-term recursion.
\begin{lemma}
    \label{lemma:qudit_coefficients}
Let $q\ge2$ and $i \in [\floor{n/2}]$. For $l\ge0$,
$C_l(n,i,q)$ satisfies the following recursion
\begin{equation}
    \label{eqn:qudit_C_recurrence}
    (l+1)C_{l+1}=\qty(i-(q-1)(n-2i+1)-(q-2)l)C_l+(q-1)(n-i+l)C_{l-1},
\end{equation}
with $C_{-1}=0$ and $C_0 = 1$.
\end{lemma}
\begin{proof}
Let $G(y)\coloneq \frac{1}{F(y)} = (1+(q-1)y)^{n+1-2i}(1-y)^i$. Taking
derivatives, we have
\begin{equation}
	\label{eqn:F_derivative}
\frac{F'(y)}{F(y)} = -\frac{G'(y)}{G(y)} =
-\frac{(n+1-2i)(q-1)}{1+(q-1)y} + \frac{i}{1-y}.
\end{equation}
With some simplification, we have
$$
\qty(1+(q-2)y-(q-1)y^2)F'(y)
=\qty(i-(q-1)(n+1-2i)+(q-1)(n+1-i)y)F(y).
$$
Comparing the coefficients of $y^l$ yields the recursion for $C_l$.
\end{proof}

\begin{lemma}
    \label{lemma:qudit_odd_moment}
Suppose $q \ge 2$ and $i \in [\floor{n/2}]$ is even.
If $\alpha_{i,0} < 0$, then $C_{l}(n,i,q) > 0$ for all $l
	\in [0,i]$.
\end{lemma}
\begin{proof}
We have shown that $C_l > 0$ for even $l \in [0,i]$ in
\autoref{lemma:qudit_even_moment}, and it suffices to consider odd $l$. By
\autoref{eqn:qudit_alpha_C}, $\alpha_{i,0}=-\frac{(q-1)n}{i}C_{i-1}$. Since $\alpha_{i,0} < 0$, $C_{i-1} > 0$.

Let $B_l\coloneq i-(q-1)(n-2i+1)-(q-2)l$, which is decreasing in $l$. By \autoref{eqn:qudit_C_recurrence} we have
$$
(l+1)C_{l+1}=B_l C_l+(q-1)(n-i+l)C_{l-1}.
$$
%Then $C_1=B_0C_0$, which is positive if and only $B_0>0$, i.e., $i>(q-1)(n+1)/(2q-1)$. 
Suppose
there is some odd $l \in [1,i-2]$ with $C_l < 0$, and let $l_0$ be the smallest
such $l$. Then%By \autoref{eqn:qudit_C_recurrence} we have
$$
l_0C_{l_0} = B_{l_0-1}C_{l_0-1} + (q-1)(n-i+l_0-1)C_{l_0-2} < 0.
$$
As $l_0$ is odd, $l_0-1$ is even and $C_{l_0-1} \ge 0$ by
\autoref{lemma:qudit_even_moment}.
By the minimality of $l_0$, $C_{l_0-2} \ge 0$. We conclude that $B_{l_0-1} < 0$.
As $B_l$ is decreasing in $l$, we have  $B_l \le B_{l_0-1} < 0$ for all $l \ge
l_0-1$. Then,
$$
(l_0+2)C_{l_0+2} = B_{l_0+1}C_{l_0+1} + (q-1)(n-i+l_0+1)C_{l_0} < 0.
$$
By induction, we have $C_{i-1} < 0$, a contradiction.
\end{proof}

%\subsection{Upper Bound of $C_l$}
Now we show the promised upper bound that $C_l \le \binom{n-i+l}{l}$.
\begin{lemma}
	\label{lemma:qudit_coeff_upper}
Suppose $q \ge 2$ and $i \in [\floor{n/2}]$ is even.
If $\alpha_{i,0} < 0$, then $C_{l}(n,i,q) \le\binom{n-i+l}{l}$ for all $l
	\in [0,i]$.
%
%	Let $q\geq 2$, $1\le i\le\floor{n/2}$ be even, and
%	$\alpha_{i,0} < 0$ as in the assumption of \cref{lemma:optimal_value}.
%	Then,
%	$$
%	C_l\le\binom{n-i+l}{l},
%	\qquad 0\le l\le i.
%	$$
\end{lemma}
\begin{proof}
By \cref{lemma:qudit_odd_moment},
we have $C_l > 0$ for all $l \in [0,i]$, where
$F(y) = \sum_{l \ge 0}C_ly^l$. By \cref{eqn:F},
$$
(1-y)^{-(n-i+1)}=F(y)\qty(1+\frac{qy}{1-y})^{n-2i+1}.
$$
Since $\qty(1+\frac{qy}{1-y})^{n-2i+1}$ has
non-negative coefficients and constant coefficient $1$,
and $C_l> 0$ for all $l \in [0,i]$, comparing the
coefficients of $y^l$ on both sides yields
$$
C_l\le [y^l](1-y)^{-(n-i+1)}
=\binom{n-i+l}{l},
\qquad 0\le l\le i.
$$
\end{proof}

\subsection{A proof of \cref{lemma:negativeness}}

This section is devoted to the proof of \cref{lemma:negativeness},
where we need to show $\alpha_{i,0}(n,q)<0$ for all even
$i \in [i(n,q),\floor{n/2}]$ and $q \in \setnd{2,3,4}$, except for
special values of $n$. When $i=i(n,q)$, it can be obtained from known results.

%the case where $q \in \setnd{2,3}$ and $i = i(n,q)$ of
%\cref{lemma:negativeness} has essentially been shown in
%\cite{Rains1998Shadow,Shi2025}.
%In the following, we first reduce the case $i > i(n,q)$ to the case
%$i = i(n,q)$, and then show the case $i = i(n,4)$.

\begin{lemma}
    \label{lemma:negativeness0}
Let $q \in \setnd{2,3,4}$ and $i=i(n,q)$ as in \cref{eqn:in2,eqn:in3,eqn:in4}.
%Assume $i \le \floor{n/2}$.
Then  we have
$$
\alpha_{i,0}(n,q) < 0,
$$
except for $q=3$ and $n \in \setnd{4,9,23,37,51}$, or $q=4$ and $n \in \setnd{4,8,21,38}$.
\end{lemma}
For $q=2,3$, \cref{lemma:negativeness0} was
shown in \cite{Rains1998Shadow,Shi2025}.
For  $q=4$, \cref{lemma:negativeness0} holds	since $\alpha_{i,0}=-\frac{3n}{i}C_{i-1}$, and
 $C_{i-1}>0$ by \cref{lemma:clq4}. For even $i \in [i(n,q),\floor{n/2}]$, it can be obtained by the induction below.

%\cref{lemma:negativeness} will be proved
%in \cref{sec:exact}.

\begin{lemma}
	\label{lemma:alpha_negativity_propagation}
	Let $q\geq 2$ and $i$ be a positive even integer with
	$i+2\le\floor{n/2}$. If $\alpha_{i,0}<0$, then
	$\alpha_{i+2,0}<0$.
\end{lemma}
\begin{proof}
	To distinguish the coefficients corresponding to different $i$,
	we write
	$$
	F_i(y)=\frac{1}{(1+(q-1)y)^{n-2i+1}(1-y)^i}
	=\sum_{l\geq 0}C_l(n,i,q)y^l.
	$$
	Since $\alpha_{i,0}<0$, by \cref{lemma:qudit_odd_moment},
	we have $C_l(n,i,q)>0$ for all $l\in [0,i]$. Note that
	$$
		F_{i+2}(y)
		=F_i(y)\frac{(1+(q-1)y)^4}{(1-y)^2}
		=F_i(y)\qty(1+(4q-2)y+O(y^2)).
	$$
	As the coefficients of $\frac{(1+(q-1)y)^4}{(1-y)^2}$ are all non-negative,
	comparing the coefficients of $y^{i+1}$ gives
	\begin{equation}
		\label{eqn:alpha_negativity_propagation}
		C_{i+1}(n,i+2,q) \ge C_{i+1}(n,i,q)+(4q-2)C_i(n,i,q).
	\end{equation}
	
	On the other hand, by \cref{eqn:qudit_C_recurrence}, we have
	$$
	(i+1)C_{i+1}(n,i,q)=\qty(i-(q-1)(n-2i+1)-(q-2)i)C_i(n,i,q)+(q-1)nC_{i-1}(n,i,q),
	$$and  $C_1(n,i,q) = i-(q-1)(n-2i+1)>0$.
	%By \cref{eqn:F_derivative}, $C_1(n,i,q) = F_i'(0) = i-(q-1)(n-2i+1)$.
	We conclude that
	$$
	C_{i+1}(n,i,q) \ge -(q-2)iC_i(n,i,q),
	$$
	as $C_1(n,i,q)$, $C_{i-1}(n,i,q)$, $C_i(n,i,q)$ are all positive.
	Consequently,
	$$
	C_{i+1}(n,i+2,q)\ge 3qC_i(n,i,q) > 0.
	$$
	Therefore, by \cref{eqn:qudit_alpha_C}, we have
	$$
	\alpha_{i+2,0}
	=-\frac{(q-1)n}{i+2}C_{i+1}(n,i+2,q)<0.
	$$
\end{proof}
By \cref{lemma:negativeness0,lemma:alpha_negativity_propagation}, we prove \cref{lemma:negativeness}.

\section{Conclusion}
\label{sec:conclusion}
In this paper, we studied the non-existence of approximate $k$-uniform
states by extending the well-studied shadow bounds on exact $k$-uniform
states.
We incorporated the $\epsilon$-approximate
uniformity condition into the framework of shadow inequalities and
formulated a linear programming problem. By explicitly determining
the optimal value of this linear programming problem for a class of
parameters, we established shadow bounds for approximate $k$-uniform
states in qubit, qutrit, and ququart systems. As a byproduct, we also
established the shadow bound for exact $k$-uniform states in ququart
systems, thereby settling a conjecture posed in
\cite{Shi2025}.

%Recently, the Scott-type bound of approximate $k$-uniform
%states has been studied in \cite{}, which is stated as below. {\color{red} 
%state it here and compare with the shadow bounds.}

%For the Scott-type bound, we revisited the approach to the generalized
%Scott bound and examined how the relaxation of the $k$-uniformity
%condition affects the relations between quantum enumerators. This
%enabled us to establish an explicit lower bound on $\epsilon$ for
%the existence of $\epsilon$-approximate $k$-uniform states in
%$(\CC^q)^{\otimes n}$ for general $q \ge 2$. Both classes of bounds
%provide quantitative refinements of their exact counterparts, in the
%sense that they not only show the non-existence of exact $k$-uniform
%states for certain parameters, but also quantify how close a pure
%state can be to satisfying the $k$-uniformity condition.

\section*{Acknowledgements}
During the development of this work, the authors were assisted by ChatGPT
(OpenAI) to perform calculations and explore possible techniques. The authors
independently wrote and examined the whole paper, and take full responsibility
for the correctness and integrity.

\appendices
\section{Proof of \autoref{lemma:alpha_value}}
\label{appsec:pf_alpha_value}
We first recall the Lagrange-B\"urmann formula
\cite{LagrangeBurmann}, which will be used in the proof of
\autoref{lemma:alpha_value}. Let $F$ be a field, and $F[[y]]$ denote the
integral domain of formal power series over $F$ \cite[Chapter
1]{henrici1974applied}. Elements in $F[[y]]$ are of the form
$$
f(y) = \sum_{t \ge 0}a_ty^t,
$$
with $a_t \in F$ for all $t \in F$. The order $\ord (f)$ of $f$ is defined as
the smallest $t \ge 0$ such that $a_t \neq 0$. It is known that $f(y)$ is a unit
in $F[[y]]$ if and only if $\ord f = 0$.

For $f(y),g(y) \in F[[y]]$, the composition $(f \circ g)(y) \in F[[y]]$ can be
defined if $\ord(g) \ge 1$. Furthermore, let $F[[y]]_1 \subset F[[y]]$ denote
the subset of formal power series of order $1$, and it is known that $F[[y]]_1$
constitute a group under composition. For $g(y) \in F[[y]]_1$, we denote by
$\hat{g}(y) \in \F[[y]]_1$ the compositional inverse of $g(y)$.

Let $F((y))$ denote the fraction field of $F[[y]]$, and $F((y))$ is known as the
field of formal Laurent series over $F$.  For $f(y) \in F[[y]]$, we have $f(y) =
y^{\ord f}h(y)$ with $\ord h = 0$, i.e., $h$ is a unit of $F[[y]]$, then
$$
\frac{1}{f(y)} = y^{-\ord f}h^{-1}(y),
$$
is a typical element of $F((y))$, where $h^{-1}(y) \in F[[y]]$ is a formal power
series. For a general formal Laurent series $l(y) \in F((y))$, we also write
$[y^t]l(y)$ to denote the coefficient of $y^t$ of $l(y)$, where $t$ may be
negative.
\begin{lemma}[Lagrange-B\"urmann {\cite[Chapter 1]{henrici1974applied}},\cite{LagrangeBurmann}]
    \label{lemma:LagrangeBurmann}
Suppose $F$ is a field of characteristic $0$, $f(y) \in F[[y]]$ and
$g(y) \in F[[y]]_1$. Then,
$$
f(\hat{g}(y)) = [y^0]f(y) +
\sum_{t \ge 1} \frac{1}{t}\qty([y^{-1}]\frac{f'(y)}{g(y)^t})y^t.
$$
\end{lemma}

With the Lagrange-B\"urmann formula (\autoref{lemma:LagrangeBurmann}), we are ready
to prove \autoref{lemma:alpha_value}.
\begin{proof}[Proof of \autoref{lemma:alpha_value}]
We consider the formal weight enumerator $A(x,y)=\sum_{t=0}^n A_tx^{n-t}y^t$ satisfying the following
two conditions:
\begin{enumerate}[label=(\arabic*)]
\item $A(x,y)$ is invariant under the quantum MacWilliams transform, i.e.,
$A(x,y) = A\qty(\frac{x+(q^2-1)y}{q},\frac{x-y}{q})$;
\item $A_r = 1, \quad A_t = 0 \text{ for all } t \in [0,\floor{n/2}] \text{ with } t \neq r$.
\end{enumerate}
We note that $A(x,y)$ is determined by these two conditions. In fact,
as $A(x,y)$ satisfies (1), $A(x,y)$ can be written in the form in
\autoref{eqn:Gleason_A}, with $c_0,c_1,\dots,c_{\floor{n/2}}$ determined by
$A_0,A_1,\dots,A_{\floor{n/2}}$ according to \autoref{eqn:A_to_c}. Thus,
$A(x,y)$ is determined.

By definition, $A(1,y)$ is of the form
$$
A(1,y) = y^r + p(y),
$$
for some polynomial $p(y)$ whose monomials are of degree at least
$\floor{n/2}+1$. By the choice of $A_t$ for $t \in [0,\floor{n/2}]$ in (2) and
\autoref{eqn:A_to_c}, we have
\[
c_i=\alpha_{i,r}.
\]
Consider
\[
A(1,y)=y^r + p(y)=\sum_{t=0}^{\floor{n/2}}c_t(1+(q-1)y)^{n-2t}\qty(y(1-y))^t.
\]
Dividing both sides by $(1+(q-1)y)^n$ gives
\[
f(y) \coloneq \frac{y^r+p(y)}{(1+(q-1)y)^n}=
\sum_{t=0}^{\floor{n/2}}c_t\qty(\frac{y(1-y)}{(1+(q-1)y)^2})^t.
\]
Let $g(y) \coloneq \frac{y(1-y)}{(1+(q-1)y)^2}$, and note that $\ord g = 1$.
Then by \autoref{lemma:LagrangeBurmann},
$$
f(\hat{g}(y)) = \sum_{t=0}^{\floor{n/2}}c_ty^t
= [y^0]f(y) + \sum_{t \ge 1}\frac{1}{t}\qty([y^{-1}]\frac{f'(y)}{g(y)^t})y^t.
$$
Comparing coefficients, we have
$$
\alpha_{i,r} = c_i = \frac{1}{i}[y^{-1}]\frac{f'(y)}{g(y)^i} =
\frac{1}{i}[y^{-1}]\qty(\frac{y^r}{(1+(q-1)y)^n})'\frac{1}{g(y)^i} +
\frac{1}{i}[y^{-1}]\qty(\frac{p(y)}{(1+(q-1)y)^n})'\frac{1}{g(y)^i}.
$$
As each monomial of $p(y)$ is of degree at least $\floor{n/2}+1$, and $\ord
\frac{1}{g(y)^i} = -i \ge -\floor{n/2}$, we have
$\ord \qty(\frac{p(y)}{(1+(q-1)y)^n})'\frac{1}{g(y)^i} \ge 0$.
In particular,
$$
[y^{-1}]\qty(\frac{p(y)}{(1+(q-1)y)^n})'\frac{1}{g(y)^i} = 0.
$$
Thus,
\begin{align*}
\alpha_{i,r} = c_i = \frac{1}{i}[y^{-1}]\qty(\frac{y^r}{(1+(q-1)y)^n})'\frac{1}{g(y)^i}
\end{align*}
The result follows by simplification.
\end{proof}

\bibliographystyle{IEEEtran}
\bibliography{bib.bib}			%bibtex entries
\end{document}